\documentclass[sigconf,10pt,nonacm]{acmart}
\hypersetup{keeppdfinfo}
\usepackage{tikz}
\usepackage{siunitx}
\usepackage{enumitem}
\usepackage{subcaption}
\usepackage{xspace}
\usepackage{graphicx}
\usepackage{mathrsfs}
\usepackage{tabularx}
\usepackage{filecontents} 
\usepackage[table]{xcolor}

\def\sys{\textsc{\textmu Sense}\xspace}  %

\setcopyright{none}

\makeatletter
\renewcommand{\@mkauthors@iii}{%
  \global\setbox\mktitle@bx=\vbox{%
    \unvbox\mktitle@bx\medskip
    \centering
    \def\@author##1{\def\@currentauthors{##1}}%
    \def\email##1##2{%
      \begin{minipage}[t]{.245\textwidth}\centering
        {\large\@currentauthors\par}%
        {\small\sffamily\urlstyle{same}\href{mailto:##2}{\nolinkurl{##2}}\par}%
      \end{minipage}}%
    \def\and{\hskip .005\textwidth}%
    \def\affiliation##1##2{\par\smallskip{\large ##2\par}}%
    \def\institution##1{##1}%
    \lineskip=5pt\lineskiplimit=4pt
    \noindent\addresses\par\medskip}}
\makeatother

\begin{document}
	\date{}
    \title{\sys: Towards Near-Zero-Power Sensor Networks}

\author{Fengyuan Zhu}
\email{jsqdzhufengyuan@sjtu.edu.cn}
\author{Mingchen Wang}
\email{wangmingchen@sjtu.edu.cn}
\author{Jianyu Luo}
\email{LuoJY_0515@sjtu.edu.cn}
\author{Linling Zhong}
\email{uranium_zll@sjtu.edu.cn}
\author{Ruoxi Liu}
\email{liuruoxi@sjtu.edu.cn}
\author{Haojin Zhu}
\email{zhu-hj@cs.sjtu.edu.cn}
\author{Xiaohua Tian}
\authornote{Xiaohua Tian is the corresponding author.}
\email{xtian@sjtu.edu.cn}
\affiliation{\institution{Shanghai Jiao Tong University}}

\begin{abstract}

The core goal of near-zero-power IoT is to reduce device power consumption to the microwatt level, enabling sensor tags and other gadgets to operate battery-free or with lifetime energy autonomy. Over the past decade, communication has been recognized as the primary power bottleneck, a challenge that has been largely addressed through backscatter communication. In this paper, we reveal a new and overlooked bottleneck: sensing itself. Contrary to the common assumption that sensing is inherently low-power, our measurements of commercial Micro-Electro-Mechanical Systems (MEMS) sensors show that sensing—particularly digitization and digital interfaces—consumes orders of magnitude more power than communication.

We present \sys, a sensor--radio architecture that connects a passive analog transducer directly to the backscatter baseband. A built-in reference state lets the receiver calibrate and digitize the sensor reading. The complete tag draws \SI{239}{\micro\watt} during continuous operation, \SI{60.2}{\percent} less than the \SI{600}{\micro\watt} peak we measured for the HDC1080 temperature sensor alone. In a bench test emulating a PT1000 sensor from \SI{-100}{\degreeCelsius} to \SI{200}{\degreeCelsius}, \sys achieves a mean absolute temperature error of \SI{0.25}{\degreeCelsius}. In a separate outdoor test at \SI{2.4}{\giga\hertz}, the tag transmits temperature readings over \SI{600}{\meter}. We also demonstrate ambient light sensing with a photoresistor at an accuracy comparable to that of a commercial sensor.

\end{abstract}

\maketitle
\pagestyle{plain}
\vspace{-2mm}
\section{Introduction}

\begin{figure}[t]
    \centering
    \includegraphics[width=0.99\linewidth]{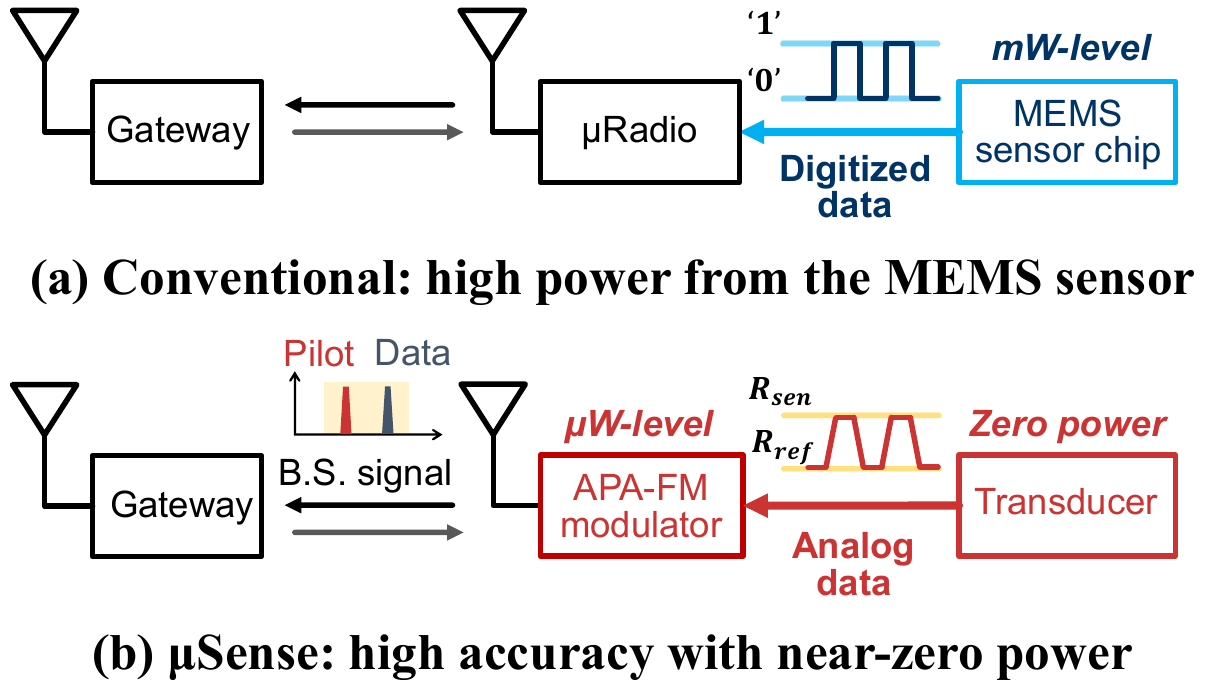}
    \vspace{-1mm}
    \caption{(a) Conventional sensor relies on MEMS sensor chips, suffering from high power. (b) \sys avoids MEMS sensors, achieving near-zero power and high accuracy simultaneously.}
    \Description{The teaser image. (a) Conventional backscatter sensor relies on MEMS sensor chips, suffering from high power. (b) \sys avoids MEMS sensors and achieves near-zero power and high accuracy simultaneously.}
    \vspace{-3mm}
    \label{fig:teaser}
\end{figure}

The vision of large-scale, pervasive IoT requires sensor nodes that can operate at near-zero power, ideally running for years without battery replacement or even entirely battery-free through energy harvesting. Achieving such ultra-low-power operation has long been hindered by communication costs, which traditionally dominate the power budget of IoT devices.  

Motivated by this vision, much of the prior work has focused on reducing communication power, with backscatter communication seen as a promising solution for microwatt-level communication \cite{ofdmaBS,mobicom20xshift,rostami2021mixiq,mobicom20spiscatter,mobicom21p2lora,mobicom21canwifibsreplacerfid,multiscatter,mobicom22rftransformer,omniscatter,ensys22wisp6,mobicom23uniscatter,nsdi24orthcatter,nsdi21syncscatter,ofdm_wifi_limit_bs,nativewifibs,dutyratio_bs,soltanaghaei2021millimetro,willow,Hawkeye}. However, most of these works do not fully evaluate the power implications of coupling backscatter radios with sensors. 

This gap stems from an assumption shaped by the rise of low-power MEMS sensors and active radios, where sensing is cheap while communication is expensive. Following this intuition, one might expect that integrating commercial MEMS sensors—the dominant form in IoT, valued for their tiny size and digital interfaces—with microwatt-level backscatter radios should naturally yield near-zero-power sensor networks, still consuming microwatt-level power.

In this paper, we challenge this assumption. We ask a fundamental question: \textit{Can simply attaching sensors to existing backscatter radios realize truly near-zero-power sensor networks?} 

Surprisingly, our answer is no. Despite the low power of the backscatter radio, we find that the act of sensing, which requires digital MEMS sensors to interface with \textmu Radio as shown in Fig.~\ref{fig:teaser}a, introduces significant overheads. Once a MEMS sensor, even with the simplest temperature sensing task, is connected to a backscatter tag, the power consumption of the entire system often jumps to the milliwatt level, an order of magnitude higher than expected. This discrepancy arises from two fundamental sensor circuit issues:

\textbf{(1) Sensor-side digitization is expensive.} Modern MEMS sensors must produce digital data for backscatter radios, making digitization a significant energy burden. Digitization here includes not only converting analog signals into digital values but also performing accurate measurement with denoising and calibration—essentially all steps from raw sensing to the final digital output. Consequently, the sensor can consume orders of magnitude more power than the entire backscatter radio. Taking the simplest temperature sensing task as an example, our experiment finds that the HDC1080 \cite{TI_HDC1080} consumes up to \SI{0.6}{\milli\watt} during temperature sensing, far exceeding the power of a backscatter radio, which is at the level of \SI[]{10}{\micro\watt} after ASIC implementation \cite{nsdi21syncscatter,ltechip,bletagisscc}.

\textbf{(2) Digital interfaces add hidden costs.} To extract digital data from MEMS sensors, the backscatter baseband must include SPI or I2C interfaces. In our experience in converting a backscatter circuit to ASIC, we observed that a minimal SPI module consumed \SI{70}{\micro\watt}, dwarfing the backscatter baseband's \SI{43}{\micro\watt} power. The power overhead mainly comes from the high-speed I/O state switching and the complexity of registers for storing serial data.

Recent systems address adjacent but different bottlenecks. R2B and GoodID reduce the MCU/interface overhead between RFID logic and external sensors \cite{mobicom20spiscatter,GoodID}, but the sensor chip still performs sensing, conditioning, and digitization. Analog backscatter systems avoid conventional on-tag ADCs by exposing sensor-induced impedance, phase, CSI, or waveform variations directly to the wireless channel \cite{hybrid_ad_bs,videostreaming, wangTagScan, haFoodLiquidSensing2020, RTsense, wangSoilMoistureSensing2020, Leggiero,mobicom18challenge_rfid_hacking_fun_profit,rfbandaid,ZenseTag}. These designs are effective for commodity compatibility, analog transport, and coarse or task-specific sensing, but they do not target calibrated, continuous, MEMS-comparable metrology while removing the MEMS sensing/digitization pipeline itself.

In this paper, we propose a novel co-designed sensor–radio architecture that minimizes a tag’s end-to-end power consumption—from sensing to communication—while maintaining operation at the \si{\micro\watt} level. Rather than treating the sensor as a black box and optimizing only the radio’s power, we explore a co-design that exploits the passive analog nature of the transducer and offloads heavy conditioning operations, analog-to-digital conversion functionalities, and calibration tasks to the receiver (Rx). 

To achieve MEMS-comparable accuracy over long communication distances, we map both physical sensing quantities and reference states directly onto the frequency-domain features of backscatter signals, thereby merging sensing and modulation into a single low-power backscatter operation. Reader-side pilot differencing provides on-site calibration of common additive frequency offsets without per-tag calibration; the measured residual multiplicative gain error remains controlled and is the dominant remaining circuit-level error source in the current prototype.

This sensor-radio co-design lowers the combined power consumption of sensing and communication to below that of normal backscatter communication alone, breaking through a fundamental barrier in current backscatter system design. Our contributions include:
\vspace{-3mm}
\begin{itemize}[leftmargin=*]
\item We reveal that in modern sensor systems with active radios, the dominant power bottleneck has traditionally been the radio, whereas in backscatter-based near-zero-power systems, this bottleneck shifts to the sensing front end. Through direct power measurements of commercial MEMS sensors and implementation experience with a backscatter ASIC, we show that simply replacing active radios with backscatter is insufficient to achieve truly near-zero-power operation.

\item We propose a new sensor network architecture that enables near-zero-power operation with accurate sensing. Its core innovation, \textit{Analog Pilot-Assisted Frequency Modulation} (APA-FM), offloads signal conditioning, analog-to-digital conversion, and calibration entirely to the gateway, eliminating the hidden costs of digital interfaces. This modulation scheme reduces total tag power consumption—from sensing to communication—to the microwatt level.

\item We design a receiver that supports high-sensitivity backscatter demodulation while efficiently performing calibration and analog-to-digital conversion of sensing data. It employs an FFT-based demodulation method that provides both high resolution and process gain, enabling reliable decoding of signals with SNRs as low as \SI{-18}{\decibel}.

\end{itemize}

We build a \sys testbed using commercial resistive temperature detectors (RTDs). The complete tag consumes \SI{239}{\micro\watt} during continuous uplink transmission, \SI{60.2}{\percent} less than the measured peak power of the HDC1080 sensor alone (\SI{600}{\micro\watt}). IC simulations indicate that an integrated implementation could reduce power consumption by up to three additional orders of magnitude. Across an emulated PT1000 temperature sweep from \SI{-100}{\degreeCelsius} to \SI{200}{\degreeCelsius}, \sys achieves a mean absolute error (MAE) of \SI{0.25}{\degreeCelsius}. In a separate outdoor test at \SI{2.4}{\giga\hertz}, the absolute temperature error stays below \SI{1}{\degreeCelsius} at a tag-to-receiver distance of \SI{600}{\meter}. We also demonstrate ambient light sensing with a photoresistor.

\vspace{-2mm}
\section{Background and Motivations}

\subsection{Basics of MEMS Sensors}\label{subsec:basics_mems}
Micro-Electro-Mechanical Systems (MEMS) sensors are the dominant form of sensors in today's IoT, covering physical, chemical, and biological modalities. They are typically integrated into compact chips with built-in digital serial interfaces, making them easy to interface with microcontrollers.

The basic structure of a MEMS sensor is illustrated in Fig.~\ref{fig:mems_bg}a. A MEMS sensor is a tightly integrated chip that includes both mechanical and electronic components. Its key subsystems include the MEMS sensing element—an analog transducer composed of mechanical components—and an ASIC, which integrates the sensor analog front-end for measurement and data communication. The ASIC itself consists of a signal conditioning circuit, a calibration circuit, an analog-to-digital converter (ADC), and a serial communication module.

The transducer converts physical stimuli into electrical signals. The signal conditioning circuit performs amplification and filtering for accurate measurement. The calibration circuit compensates for temperature or voltage-induced drift. The ADC digitizes the analog signal, and the serial interface (e.g., SPI or I\textsuperscript{2}C) enables data transmission.

The analog transducer is passive, so the ASIC accounts for most of the sensor's power consumption. Processing the raw sensor signal can draw milliwatts, and the serial interface can add another \SI{100}{\micro\watt} or more.

\subsection{Power Overheads from MEMS Sensors}

The application of MEMS sensor in a near-zero-power sensor brings two aspects of power overheads. One is from the MEMS sensor ASIC, which reaches \SIrange{100}{1000}{\micro\watt} level for digitization of the sensor data, and the other is from the serial communication interface (the hidden costs).

\subsubsection{Direct Power Overhead from MEMS ASIC}
We survey representative commercial MEMS sensors and extract their power consumption from datasheets across different sampling rates, as summarized in Tab.~\ref{tab:sensor_power}. Interestingly, the reported power varies significantly with sampling rate, leading to orders-of-magnitude differences in actual consumption.  

\begin{figure}
    \centering
    \includegraphics[width=1.0\linewidth]{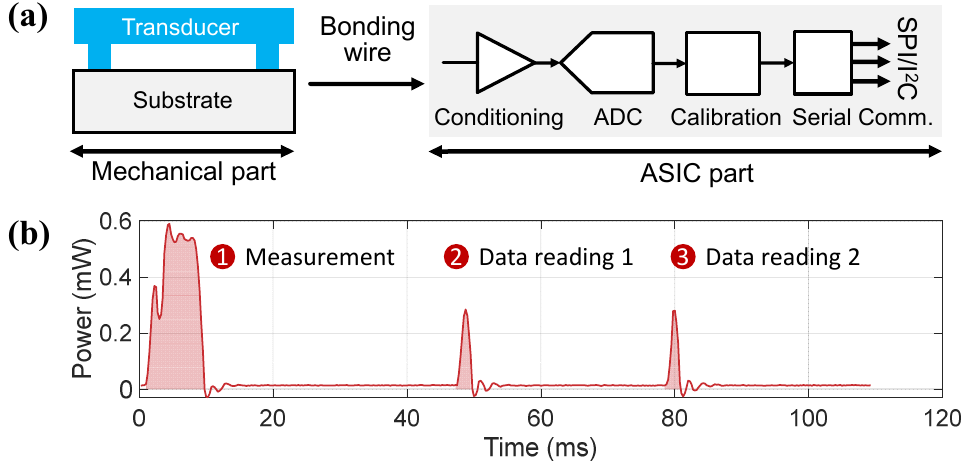}
    \vspace{-8mm}
    \caption{(a) MEMS sensor consists of a passive mechanical part and an active ASIC. (b) Measured \textit{mW}-level power consumption of a MEMS temperature sensor chip HDC1080 \cite{TI_HDC1080}.}
    \vspace{-3mm}
    \label{fig:mems_bg}
\end{figure}

Power averaged over a full second can obscure the short bursts of power needed for sensing. For the HDC1080, Table~\ref{tab:sensor_power} lists \SI{2}{\micro\watt} on average at \SI{1}{\hertz} and \SI{535}{\micro\watt} during active operation. In our measurements, the HDC1080 reaches a peak of \SI{600}{\micro\watt} during the millisecond-scale temperature conversion (Fig.~\ref{fig:mems_bg}b). We use this measured peak as the reference for the prototype power comparison in Sec.~\ref{sec:implementation}.

This discrepancy is particularly important because IoT transmissions are bursty: a typical sensor data packet lasts only \SIrange{1}{100}{\milli\second}, which is comparable to the measurement time of many MEMS sensors. Consequently, it is misleading to use the 1~Hz duty-cycled average power commonly reported in datasheets. Instead, the relevant sensing cost must be calculated from the active power during measurement, which should then be added to the backscatter communication power. Together, these constitute the true per-packet power consumption of a sensor node.

\begin{table}[t]
\centering
\caption{Datasheet values for active and 1\,Hz duty-cycled power consumption of MEMS sensors.}
\vspace{-2mm}
\label{tab:sensor_power}
\renewcommand{\arraystretch}{1.2}
\setlength{\tabcolsep}{3pt}
\begin{tabular*}{\linewidth}{@{\extracolsep{\fill}\hspace{\tabcolsep}}l l c c}
\hline
\rowcolor{gray!20}
\textbf{Sensor} & \textbf{Type} & \textbf{Active} & \textbf{Mean at 1\,Hz} \\
\hline
HDC1080~\cite{TI_HDC1080}   & Temperature    & 535\,$\mu$W  & 2\,$\mu$W \\
LIS2DE12~\cite{ST_LIS2DE12}   & Accelerometer & 611\,$\mu$W & 6\,$\mu$W \\
BMP388~\cite{Bosch_BMP388}   & Pressure      & 2310\,$\mu$W & 11\,$\mu$W \\
\hline
\end{tabular*}
\end{table}

\subsubsection{Hidden Power Overhead from Digital Interfaces}
\begin{figure}[t]
    \centering
    \begin{subfigure}{0.4\linewidth}
        \centering
        \includegraphics[width=0.92\linewidth]{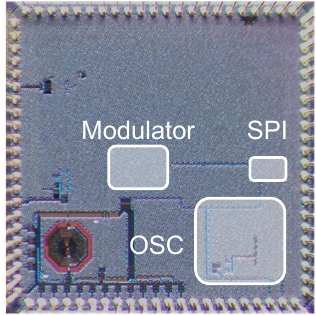}
        \caption{}
        \label{fig:subfig1}
    \end{subfigure}%
    \begin{subfigure}{0.58\linewidth}
        \centering
        \includegraphics[width=0.95\linewidth]{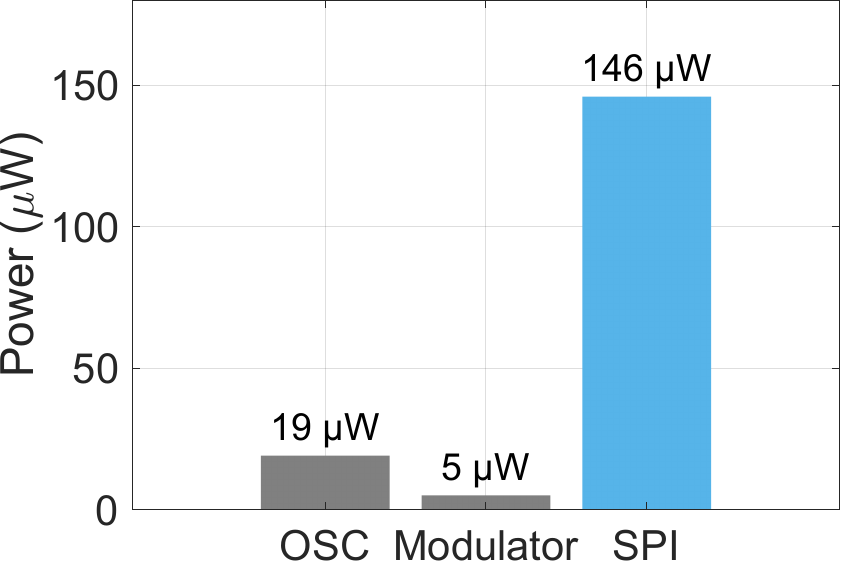}
        \caption{}
        \label{fig:subfig2}
    \end{subfigure}
    \vspace{-3mm}
    \caption{(a) Backscatter IC with SPI module for MEMS sensor data reading. (b) Comparison of power among SPI and other main circuits.}
    \vspace{-3mm}
    \label{fig:mems_power}
\end{figure}

Extracting data from a MEMS sensor requires the backscatter tag to support a digital interface such as SPI or I\textsuperscript{2}C, which introduces significant additional power costs. In our prior backscatter IC implementation, we integrated both a full backscatter baseband and an SPI-compliant serial communication module capable of reading external sensor data. We observe that enabling the SPI module for sensor data access consumes \SI{146}{\micro\watt}---around 6$\times$ the combined power of the tag’s main circuits (oscillator and modulator), which together draw only \SI{24}{\micro\watt}. The detailed breakdown is shown in Fig.~\ref{fig:mems_power}.  

Although some sensors employ I\textsuperscript{2}C instead of SPI, the underlying power behavior remains the same: I/O driver circuits and register toggling dominate the consumption during serial communication. Thus, the hidden power overhead from digital interfaces is fundamentally unavoidable.  

\subsubsection{Total Power Overheads}

We now combine the direct and hidden power overheads of MEMS sensors in a conventional MEMS-based backscatter tag. Consider a tag where the backscatter radio interfaces with a MEMS sensor via SPI. The SPI interface consumes \SI{0.15}{\milli\watt}, while the MEMS sensor itself draws \SI{0.6}{\milli\watt}. In contrast, the backscatter circuit requires only \SI{24}{\micro\watt}. This back-of-the-envelope calculation shows that sensing accounts for over 96\% of the tag’s total power consumption.

\textbf{Remarks:} These findings motivate our core design philosophy in \sys: just as backscatter offloads carrier generation to the gateway, sensor digitization should also be offloaded to achieve near-zero-power operation. By eliminating both on-tag digitization and the SPI/I\textsuperscript{2}C interface, the overall power consumption of the tag can be reduced by orders of magnitude.

\begin{figure}
    \centering
    \includegraphics[width=0.99\linewidth]{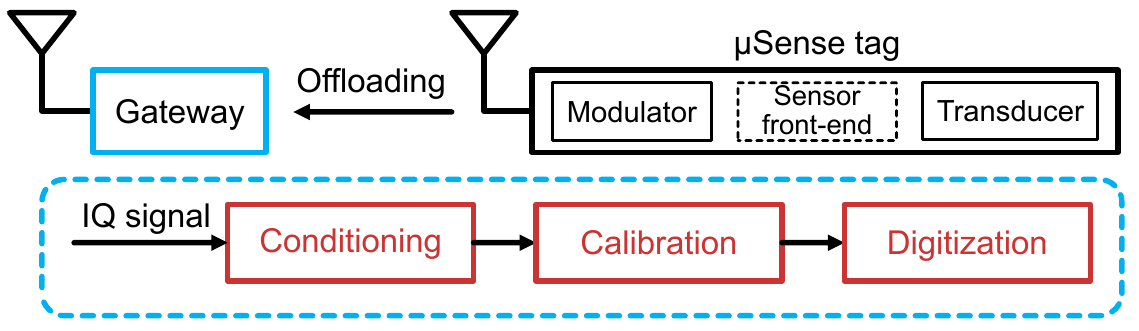}
    \vspace{-2mm}
    \caption{Offloading sensor functions to the gateway.}
    \vspace{-3mm}
    \label{fig:bidea}
\end{figure}

\vspace{-2mm}
\section{Key Idea and Challenges}\label{sec:basicchallenge}
Our core idea is to offload the power-hungry sensor data digitization---traditionally performed on the MEMS sensor chip---to the gateway. As shown in Fig.~\ref{fig:bidea}, the red blocks denote the tasks shifted away from the tag. These correspond to the active operations in the MEMS ASIC handled by the sensor front-end, including signal conditioning, calibration, and digitization. By migrating these functions to the gateway, we substantially reduce the sensing overhead on the tag.

However, realizing this idea introduces several challenges:
\begin{itemize}[leftmargin=*]
    \item \textbf{C1: How to modulate without losing sensing accuracy?}  
    \sys must achieve ultra-low power consumption without sacrificing sensing accuracy compared to conventional MEMS sensors. This is challenging for two reasons. (1) Gateway ADCs are optimized for communication rather than sensing, and thus have limited amplitude resolution. (2) Backscatter signals experience severe attenuation, with a degradation factor of $1\times10^8$ over just \SI{1}{\meter}. These factors render naive amplitude modulation infeasible.
    
    \item \textbf{C2: How to demodulate for reliable calibration?}  
    \sys must support calibration to correct sensing offsets, which can otherwise cause large errors. This requires two capabilities. First, tags must generate reference signals to enable calibration at the gateway. Second, the gateway must employ highly sensitive demodulation that can reliably detect both data and reference signals from \sys tags, even under below-\SI{0}{\decibel} SNR conditions, and apply effective calibration. 
    
    \item \textbf{C3: How to enable concurrent transmissions?}  
    \sys should support concurrent transmissions on par with conventional backscatter systems that upload digitized sensor data \cite{ofdmabs2,digiscatter,sdphy,mobicom21p2lora,netscatter}. Such capability is essential for dense deployments, including smart manufacturing, smart farming, and hospital environments.
\end{itemize}
\vspace{-1mm}

To address these challenges, \sys adopts the following methods:
\vspace{-1mm}
\begin{itemize}[leftmargin=*]
    \item \textbf{S1: Analog pilot-assisted frequency modulation (APA-FM).}  
    APA-FM jointly addresses C1 and part of C2. First, frequency modulation encodes sensing information in the frequency peaks of the backscatter signal, which are robust to path loss (amplitude changes) and multipath effects (phase changes). Thus, sensing accuracy depends only on the receiver’s frequency resolution, determined by the FFT length. Second, APA-FM introduces a pilot tone in addition to the sensing data. The pilot provides a reference state that reflects the tag’s instantaneous frequency offset, enabling calibration at the receiver (see Sec.~\ref{subsec:apafm}). 
    
    \item \textbf{S2: Tag signal modeling and FFT-based demodulation.}  
    This method addresses the remaining part of C2. We establish a signal model for APA-FM and develop a demodulation theory that accounts for both carrier frequency offset (CFO) and random oscillator errors on the tag (see Sec.~\ref{subsec:tagdesign}). We show that these imperfections can be elegantly canceled through a simple differentiation process. Furthermore, we adopt FFT-based demodulation, which provides a processing gain proportional to the FFT window length, enabling reliable decoding with a 99\% success rate even at \SI{-18}{\decibel} SNR—where the signal is $63\times$ weaker than noise (see Sec.~\ref{subsec:rxdesign}). 
    
    \item \textbf{S3: Efficient spectrum planning.}  
    This method addresses C3. We design a spectrum allocation strategy that enables high-concurrency sensing. First, we model the frequency occupation according to each tag’s sensing dynamic range. Second, we account for oscillator-induced random frequency errors (validated empirically) and insert guard intervals accordingly. This spectrum planning accommodates at least 12 concurrent tags within a \SI{2}{\mega\hertz} band (see Sec.~\ref{subsec:fdma}). 
\end{itemize}

\vspace{-2mm}
\section{\sys System Design}\label{sec:system_design}
We now present the main design of \sys. The system co-designs communication and sensing, and we use a temperature sensing task as a running example. Specifically, we adopt a standard PT1000 RTD as the transducer, which follows a fixed polynomial relation between temperature and resistance. We focus on the range \SIrange{-100}{200}{\celsius}, which covers most commercial sensors and supports both household and industrial applications.

\vspace{-1mm}
\subsection{Analog Pilot-Assisted Frequency Modulation}\label{subsec:apafm}
\begin{figure}
    \centering
    \includegraphics[width=0.80\linewidth]{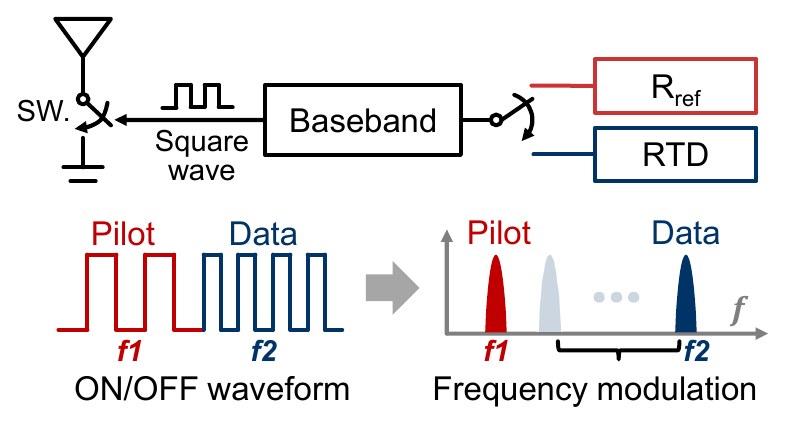}
    \vspace{-3mm}
    \caption{APA-FM modulation in \sys.}
    \vspace{-3mm}
    \label{fig:system_overview}
\end{figure}

The core design of \sys is \emph{Analog Pilot-Assisted Frequency Modulation} (APA-FM). The scheme is shown in the upper part of Fig.~\ref{fig:system_overview}. To embed both a reference state for calibration and a sensing state for measurement, the tag’s baseband alternates its connection between a dedicated reference resistor $R_{ref}$ and the RTD. This switching produces square waves at two distinct frequencies.

The square waves drive the RF switch, causing the reflection coefficient to alternate between $-1$ and $1$. The corresponding time-domain waveform and spectrum appear in the lower part of Fig.~\ref{fig:system_overview}. In essence, \sys uses frequency modulation, where the square wave frequency encodes the analog sensor data. The modulation operates in two stages:

\vspace{-1mm}
\begin{itemize}[leftmargin=*]
    \item \textbf{Pilot stage.} The baseband connects to $R_{ref}$ and generates a square wave at a fixed frequency determined by $R_{ref}$. We choose $R_{ref}$ to fall outside the resistance range of the target temperature range. This stage corresponds to the red peak in the spectrum. 
    \item \textbf{Data stage.} The baseband connects to the RTD and generates a square wave whose frequency depends on the RTD resistance. The resistance maps to the temperature $T$ based on the RTD’s physical characteristics. This stage corresponds to the blue peak in the spectrum. 
\end{itemize}
\vspace{-1mm}

The tag periodically alternates between the two stages with equal duty cycles (50\%), producing a dual-peak spectrum. Upon receiving and demodulating the backscattered signal, the receiver measures the two frequencies and calibrates the sensor reading accordingly. 

Details of the tag circuit for generating square waves and the resistance-to-frequency mapping appear in Sec.~\ref{subsec:tagdesign}, while the receiver design for conditioning, calibration, and digitization is described in Sec.~\ref{subsec:rxdesign}.

\vspace{-1mm}
\subsection{Tag Design} \label{subsec:tagdesign}
\subsubsection{Modulator Circuit Structure}
\begin{figure}
    \centering
    \includegraphics[width=0.92\linewidth]{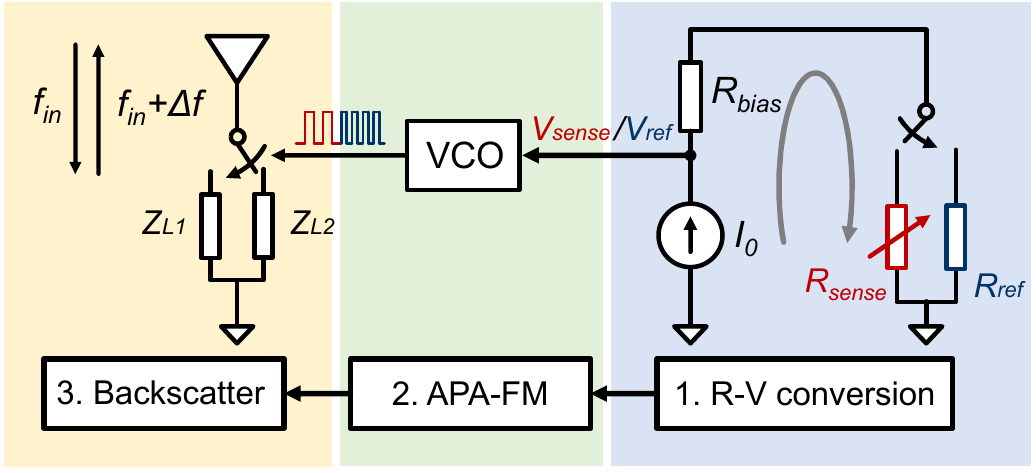}
    \vspace{-3mm}
    \caption{Tag modulator design and workflow.}
    \vspace{-3mm}
    \label{fig:tag_mod}
\end{figure}

To embed sensing information into the backscattered signal, \sys employs a VCO-based modulator, as shown in Fig.~\ref{fig:tag_mod}. The modulator operates in three steps: (a) resistance-to-voltage conversion with a current source, (b) APA-FM modulation to produce a frequency-modulated square wave, and (c) backscatter modulation using a simple impedance network.

The incident excitation signal has frequency $f_{in}$, while the backscattered signal shifts to $f_{in}+\Delta f$. The frequency shift $\Delta f$ is realized through an impedance pair, where $Z_{L1}$ and $Z_{L2}$ are set to $+\infty$ and $0$~\si{\ohm}, respectively. The switch is driven by a VCO that oscillates at frequency $f_{VCO}=\Delta f$, controlled by the sensing voltage $V_{sense}$:
\begin{equation}
    f_{VCO} = k \cdot V_{sense} + f_0, 
    \label{eq:fvco}
\end{equation}
where $k$ is the VCO gain and $f_0$ is the baseline frequency. 

The sensing voltage $V_{sense}$ depends on whether the tag is in the sensing or reference state:
\begin{equation}
    V_{sense} = \begin{cases} 
			I_0 \cdot (R_{bias}+R_{sense}), & \text{sensing state,} \\
			I_0 \cdot (R_{bias}+R_{ref}), & \text{reference state,} 
		\end{cases} 
    \label{eq:vsense}
\end{equation}
where $I_0$ is the output of a constant current source, $R_{bias}$ is a fixed tag-specific resistor, $R_{sense}$ is the RTD resistance that varies with temperature, and $R_{ref}$ is the reference resistor shared across tags.

The reader uses the received pilot in every measurement to cancel instantaneous additive frequency offsets, requiring no per-tag calibration. Variation in the effective slope $kI_0$ remains as a small multiplicative residual; Sec.~\ref{subsubsec:demod_theory} bounds its impact.

The frequency shift serves two key purposes: (a) it suppresses self-interference from the excitation signal, and (b) it enables frequency-division multiple access (FDMA), supporting concurrent transmissions from multiple tags.

Switching between $R_{sense}$ and $R_{ref}$ can be controlled by a \si{\pico\watt}-level relaxation oscillator whose power can be neglected.

\subsubsection{Modeling of Backscatter Signal}
The backscatter signal of \sys depends on the physical properties of the transducer (PT1000 RTD) and the tag circuit design. This model provides the foundation for temperature measurement and calibration at the receiver (Sec.~\ref{subsec:rxdesign}).

\begin{figure}
    \centering
    \includegraphics[width=0.8\linewidth]{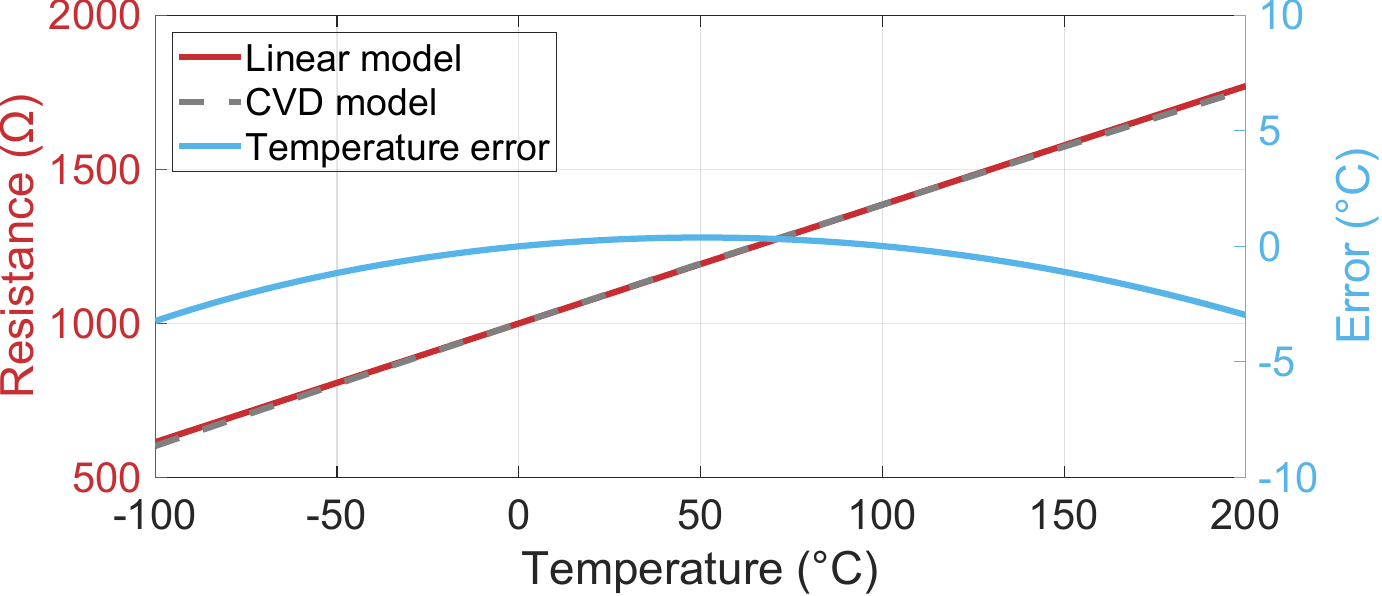}
    \vspace{-3mm}
    \caption{Error of linear approximation compared to the CVD model for a PT1000 RTD.}
    \vspace{-3mm}
    \label{fig:cvd_model}
\end{figure}

\textbf{RTD resistance–temperature relation.}
A PT1000 RTD is made of platinum and has a nominal resistance of \SI{1000}{\ohm} at \SI{0}{\celsius}. Its resistance exhibits a nonlinear dependence on temperature. Since our target range is wide (\SIrange{-100}{200}{\celsius}), a simple linear model introduces significant error. Instead, we use the Callendar–Van Dusen (CVD) equation:
\begin{equation}
    \begin{aligned}
    R_{sense}(T) = g(T) &= R_0(1 + AT + BT^2 + \Gamma(T)),\\
    \Gamma(T) &=
    \begin{cases}
    0, & T \ge 0,\\
    C(T-100)T^3, & T < 0.
    \end{cases}
    \end{aligned}
    \label{eq:rsense}
\end{equation}
where $R_0 = \SI{1000}{\ohm}$, $A = 3.9083\times10^{-3}$, $B = -5.775\times10^{-7}$, and $C = -4.183\times10^{-12}$; the $C$ term applies only below \SI{0}{\celsius}.  
As shown in Fig.~\ref{fig:cvd_model}, the linear model deviates from the CVD model by up to \SI{3.2}{\celsius}, which is unacceptable for accurate sensing. The CVD equation is physically defined and highly precise; residual errors arise only from manufacturing tolerances in RTDs.

\textbf{Temperature–signal relation.}
Next, we combine the RTD resistance model with the tag’s modulation circuit. From Eq.~\ref{eq:vsense}, the VCO frequency is determined by the RTD or reference resistor. Substituting $R_{sense}(T)$ from Eq.~\ref{eq:rsense}, the backscatter signal in the sensing state is:
\begin{equation}
    s_{\mathrm{d,tag}}(t) 
    = \exp\!\Big(j\,2\pi\big(k I_0 (R_{bias} + R_{sense}(T)) + f_0\big)\,t\Big), 
    \label{eq:s1t}
\end{equation}
while in the reference state it is:
\begin{equation}
    s_{\mathrm{p,tag}}(t) 
    = \exp\!\Big(j\,2\pi\big(k I_0 (R_{bias} + R_{ref}) + f_0\big)\,t\Big). 
    \label{eq:s2t}
\end{equation}
Thus, the backscattered frequency exhibits a polynomial dependence on temperature, achieving frequency modulation of sensor data.

\textbf{Summary.}
On the tag side, the process unfolds as follows:  
(1) the RTD resistance is converted to a voltage (\emph{R-to-V}),  
(2) the voltage drives the VCO to generate a frequency shift (\emph{V-to-f}),  
(3) the tag alternates between the RTD and a reference resistor for pilot insertion, and  
(4) the VCO output controls the RF switch for backscatter transmission.  
At the receiver, the workflow is reversed to demodulate and calibrate the sensor data, as described in Sec.~\ref{subsec:rxdesign}.

\vspace{-1mm}
\subsection{FFT-based Rx Demodulation}\label{subsec:rxdesign}
Leveraging the characteristics of APA-FM, we design an efficient demodulation scheme that operates entirely in the frequency domain using FFT-based processing.

\subsubsection{Demodulation Theory}\label{subsubsec:demod_theory}
The received backscatter signal experiences both linear channel effects and nonlinear distortions from hardware imperfections:
\begin{equation}
    r(t) \;=\; 
    \underbrace{A e^{j\varphi}}_{\text{Channel}}
    \;\underbrace{e^{j2\pi\Delta f_{\mathrm{CFO}} t}\; e^{j2\pi \Delta f_{\mathrm{Err}}t}}_{\text{Hardware}}
    \; s_{\mathrm{tag}}(t) \;+\; n(t), 
    \label{eq:rx_model}
\end{equation}
where $s_{\mathrm{tag}}(t)$ is the tag signal (sensing or reference), $A e^{j\varphi}$ is the complex channel gain, $\Delta f_{\mathrm{CFO}}$ is the carrier frequency offset (CFO) between Tx and Rx, $\Delta f_{\mathrm{Err}}$ is the VCO frequency error due to hardware variation, and $n(t)$ is AWGN.  
Since modulation is fully analog, no sampling frequency offset (SFO) arises.  

The linear channel term only affects amplitude and phase, leaving frequency intact. Thus, FFT-based demodulation directly extracts the spectral peaks. The resulting instantaneous frequencies are:
\begin{align}
    f_{d,tag} &= kI_0(R_{bias}+R_{sense})+f_0 +\Delta f_{\mathrm{CFO}} + \Delta f_{\mathrm{Err}}, \quad \text{(sensing)} \label{eq:finalf1}\\
    f_{p,tag} &= kI_0(R_{bias}+R_{ref})+f_0 +\Delta f_{\mathrm{CFO}} + \Delta f_{\mathrm{Err}}. \quad \text{(reference)}\label{eq:finalf2}
\end{align}

Both CFO and VCO errors appear as common-mode offsets and are eliminated by differencing:
\begin{equation}
    f_{d,tag}-f_{p,tag} = kI_0 (R_{sense}-R_{ref}). 
    \label{eq:deltaf}
\end{equation}
Thus, the RTD resistance is recovered as
\begin{equation}
    R_{sense} = (kI_0)^{-1}(f_{d,tag}-f_{p,tag}) + R_{ref}, 
    \label{eq:f2r}
\end{equation}

\begin{figure}[t]
    \centering
    \begin{subfigure}{0.47\linewidth}
        \centering
        \includegraphics[width=\linewidth]{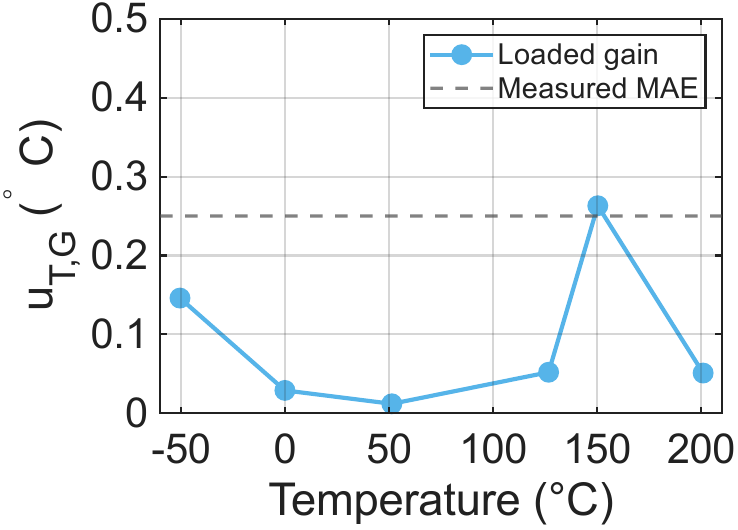}
        \vspace{-5mm}
        \caption{}
        \label{fig:loaded_gain_uncertainty}
    \end{subfigure}
    \hfill
    \begin{subfigure}{0.47\linewidth}
        \centering
        \includegraphics[width=\linewidth]{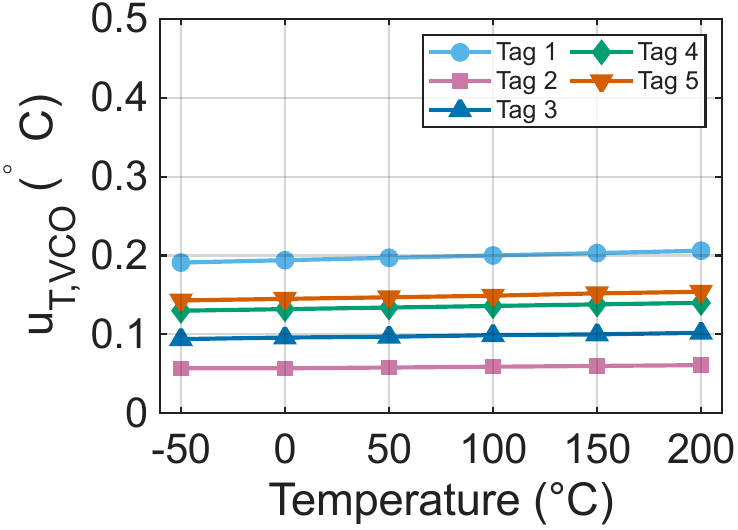}
        \vspace{-5mm}
        \caption{}
        \label{fig:vco_uncertainty}
    \end{subfigure}
    \vspace{-4mm}
    \caption{Measured multiplicative-error uncertainty from (a) the loaded voltage chain and (b) the VCO.}
    \vspace{-2mm}
    \label{fig:mult_error_exp}
\end{figure}

\noindent\textbf{Residual multiplicative error.}
Pilot differencing cancels additive offsets without per-tag calibration, but variation relative to the nominal conversion gain $kI_0$ used by the receiver produces a multiplicative residual. Let the actual gain be $(1+\epsilon)kI_0$; the resulting first-order temperature error is
\begin{equation}
    |\Delta T|
    \approx
    \frac{|\epsilon|\cdot |R_{sense}-R_{ref}|}{|g'(T)|}.
    \label{eq:mult_error_t}
\end{equation}
For our PT1000 range and $R_{ref}=\SI{300}{\ohm}$, worst-case sensitivity occurs at \SI{200}{\celsius}: $|R_{sense}-R_{ref}|/|g'(T)|=\SI{396.7}{\celsius}$, so 0.1\% gain error contributes \SI{0.397}{\celsius}. We characterize two contributors separately (Fig.~\ref{fig:mult_error_exp}). With the LTC6990 connected as its actual load, the assembled voltage chain has median/mean/maximum propagated uncertainties of \SI{0.052}{\celsius}, \SI{0.092}{\celsius}, and \SI{0.263}{\celsius} across six resistance settings. Separately, linear calibration of five standalone LTC6990 configurations over \SIrange{0.15}{0.45}{\volt} gives midpoint-fit RMS residuals of \SIrange{13}{85}{\hertz}. Using the remeasured per-tag sensitivity, the propagated VCO uncertainty spans \SIrange{0.057}{0.206}{\celsius}. We report these half-range and RMS quantities separately rather than assume independence. RTD self-heating remains below \SI{0.009}{\celsius} ($I_0\approx\SI{7}{\micro\ampere}$, $P<\SI{86.2}{\nano\watt}$). Thus, after common additive offsets are removed, multiplicative variation is the dominant measured circuit-level contributor to the remaining sensing error.

The temperature estimate then follows directly from the inverse CVD mapping:
\begin{equation}
    T = g^{-1}(R_{sense}) 
      = g^{-1}\!\left((kI_0)^{-1}(f_{d,tag}-f_{p,tag}) + R_{ref}\right).
    \label{eq:T_est}
\end{equation}

\begin{figure}
    \centering
    \includegraphics[width=0.8\linewidth]{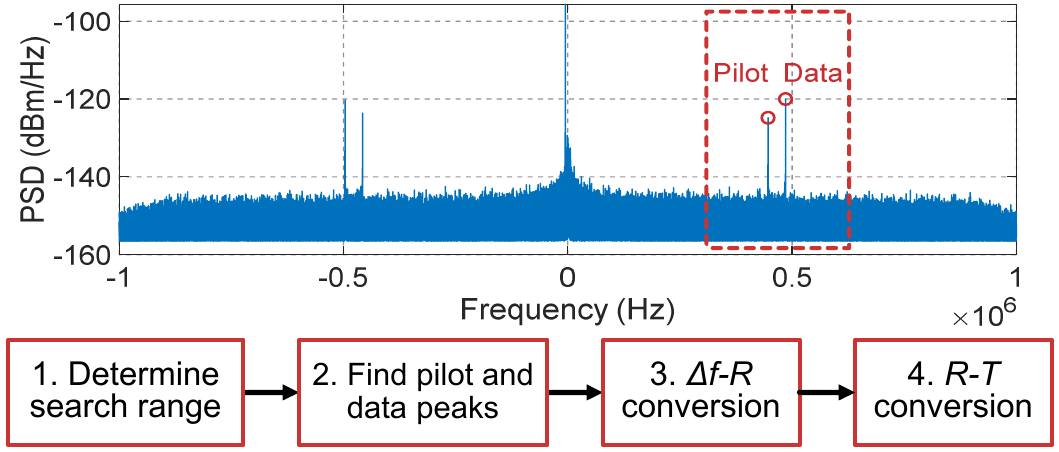}
    \vspace{-3mm}
    \caption{FFT-based Rx demodulation flow.}
    \vspace{-3mm}
    \label{fig:rxworkflow}
\end{figure}

\subsubsection{Demodulation and Calibration Workflow}
Building on the theory above, we now describe the receiver workflow for demodulation and calibration. Processing operates directly on the in-phase and quadrature (IQ) samples from the ADCs (Fig.~\ref{fig:bidea}). The complete workflow is shown in Fig.~\ref{fig:rxworkflow}.  

In the frequency spectrum, the receiver identifies two peaks corresponding to the pilot and sensing states. Their frequency separation $\Delta f$ is converted to resistance (\emph{f–R conversion}) and then mapped to temperature via the inverse CVD relation (\emph{R–T conversion}, Eq.~\ref{eq:T_est}). The workflow proceeds as follows:  

\begin{itemize}[leftmargin=*]
    \item \textbf{Search range estimation.} Based on $R_{ref}$, $kI_0$, and $R_{bias}$, the receiver coarsely predicts the frequency span between pilot and data peaks using Eqs.~\ref{eq:finalf1} and \ref{eq:finalf2}. The offset terms are small in practice: for a \SI{2.4}{\giga\hertz} Tx/Rx, $\Delta f_{\mathrm{CFO}} < \SI{5}{\kilo\hertz}$, and for our \sys prototype, $\Delta f_{\mathrm{Err}} < \SI{0.12}{\kilo\hertz}$.  
    \item \textbf{Peak detection.} Ideally, pilot and data peaks have equal power under proper FFT windowing. In practice, noise introduces imbalance. We apply a lightweight two-step search: (1) locate the strongest peak in the search range, and (2) exclude its \SI{200}{\hertz} neighborhood before identifying the second-strongest peak.  
    \item \textbf{\boldmath{$\Delta f$–R conversion.}} With $f_{p,tag}$ and $f_{d,tag}$ detected, the resistance $R_{sense}$ is computed via Eq.~\ref{eq:f2r}. This step also cancels out $\Delta f_{\mathrm{Err}}$, which is common to both peaks.  
    \item \textbf{\boldmath{R–T conversion.}} Finally, $R_{sense}$ is mapped to temperature using the inverse CVD function (Eq.~\ref{eq:T_est}).  
\end{itemize}

\subsubsection{Achieving High Sensing Resolution}
High sensing resolution requires fine frequency-grid evaluation.  
Consider a received burst $x[n]$ sampled at rate $f_s$ with $N_0$ complex samples.  
Zero-padding the sequence to $N_{\mathrm{FFT}}$ points yields an FFT frequency resolution of
\begin{equation}
    \Delta f_{\mathrm{res}} = \frac{f_s}{N_{\mathrm{FFT}}}.
\end{equation}

\begin{figure}[t]
    \centering
    \begin{subfigure}{0.46\linewidth}
        \centering
        \includegraphics[width=0.99\linewidth]{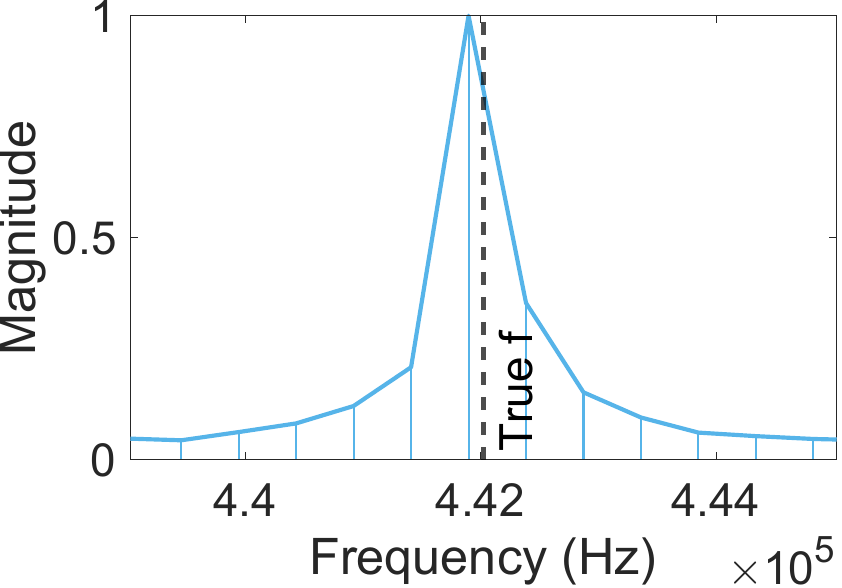}
        \vspace{-3mm}
        \caption{$N_{\mathrm{FFT}}=2^{12}$}
        \label{fig:fft_small}
    \end{subfigure}
    \hfill
    \begin{subfigure}{0.46\linewidth}
        \centering
        \includegraphics[width=0.99\linewidth]{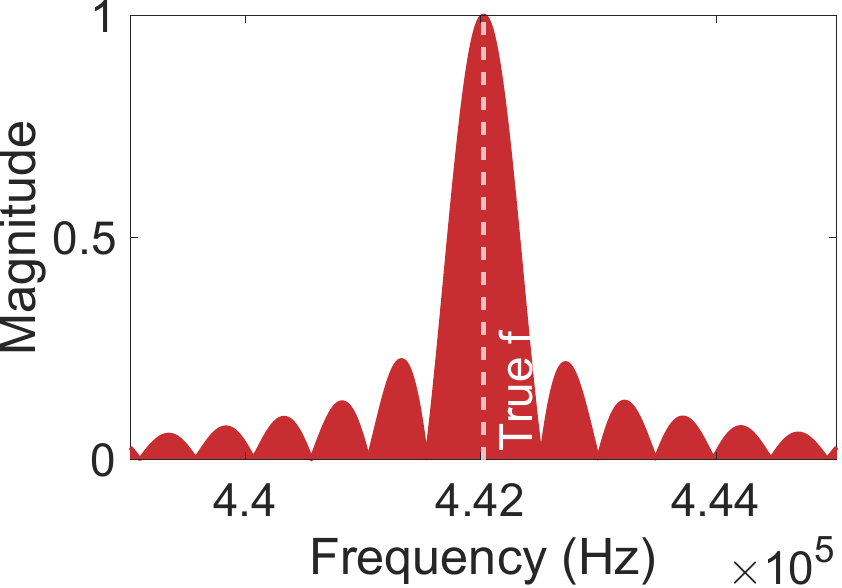}
        \vspace{-3mm}
        \caption{$N_{\mathrm{FFT}}=2^{18}$}
        \label{fig:fft_large}
    \end{subfigure}
    \vspace{-3mm}
    \caption{Impact of FFT length on frequency resolution. (a) Insufficient resolution. (b) Sufficient resolution.}
    \vspace{-3mm}
    \label{fig:fft_res}
\end{figure}

As Fig.~\ref{fig:fft_res} shows, padding from $N_{\mathrm{FFT}}=2^{12}$ to $2^{18}$ gives a \SI{7.63}{\hertz} grid and improves peak localization. It does not add observations or suppress physical VCO variation, which Fig.~\ref{fig:mult_error_exp} bounds separately.

To guarantee sensing accuracy, $\Delta f_{\mathrm{res}}$ must correspond to a resistance step no larger than the target resistance resolution $\Delta R_{\mathrm{tar}}$:
\begin{equation}
    \Delta f_{\mathrm{res}} \cdot (kI_0)^{-1} \;\leq\; \Delta R_{\mathrm{tar}}.
\end{equation}
We conservatively set $\Delta R_{\mathrm{tar}}=\SI{0.2}{\ohm}$, which is tighter than a \SI{0.2}{\celsius} temperature step for a PT1000 RTD over our operating range. With $kI_0 = \SI{56.4}{\per\second\per\ohm}$, the requirement becomes $\Delta f_{\mathrm{res}} \leq \SI{11.3}{Hz}$. With a receiver sampling rate of $f_s = \SI{2}{MHz}$, this translates to $N_{\mathrm{FFT}} = 2^{18}$.  

\subsubsection{Achieving Long-range Communication}
We enable long-range communication by leveraging long signal segments, which yield FFT process gain and thereby improve receiver sensitivity.

We first illustrate how the FFT provides this process gain.  
Suppose a tag transmits at frequency $f_{\text{tag}}$ within the Rx band. The received signal can be expressed as
\begin{equation}
    s_{\text{tag}}[n] = A \cdot e^{j 2\pi f_{\text{tag}}/f_s \, n} + z_n, 
\end{equation}
where $n$ is the sample index, $z_n \sim \mathcal{N}(0,\sigma^2)$ is additive white Gaussian noise, and $\sigma^2$ denotes the noise power.  
If $\frac{f_{\text{tag}}}{f_s} N_{\text{FFT}}$ aligns exactly with FFT bin $k_0$, applying an $N_{\text{FFT}}$-point FFT ($N_{\text{FFT}} > N_0$ with zero-padding) yields
\begin{equation}
    S[k_0] = \sum_{n=0}^{N_0-1} s_{\text{tag}}[n] \cdot e^{-j 2\pi \frac{k_0 n}{N_{\text{FFT}}}}. \label{eq:dft}
\end{equation}
Substituting $s_{\text{tag}}[n]$ gives
\begin{equation}
    S[k_0] = \sum_{n=0}^{N_0-1} A \;+\; \sum_{n=0}^{N_0-1} z_n \cdot e^{-j 2\pi \frac{k_0 n}{N_{\text{FFT}}}}. 
\end{equation}
Taking expectations, the signal component adds coherently, scaling as $|A|^2 N_0^2$, while the noise adds incoherently, scaling as $\sigma^2 N_0$.  
Thus, the post-FFT SNR is
\begin{equation}
    \text{SNR}_{\text{FFT}} = \frac{|A|^2 N_0^2}{\sigma^2 N_0} = \frac{|A|^2}{\sigma^2} \cdot N_0. \label{eq:process_gain}
\end{equation}
Compared to the raw SNR $\tfrac{|A|^2}{\sigma^2}$, the FFT improves SNR by a linear factor of $N_0$, which is the essence of its process gain.

\begin{figure}
    \centering
    \includegraphics[width=0.80\linewidth]{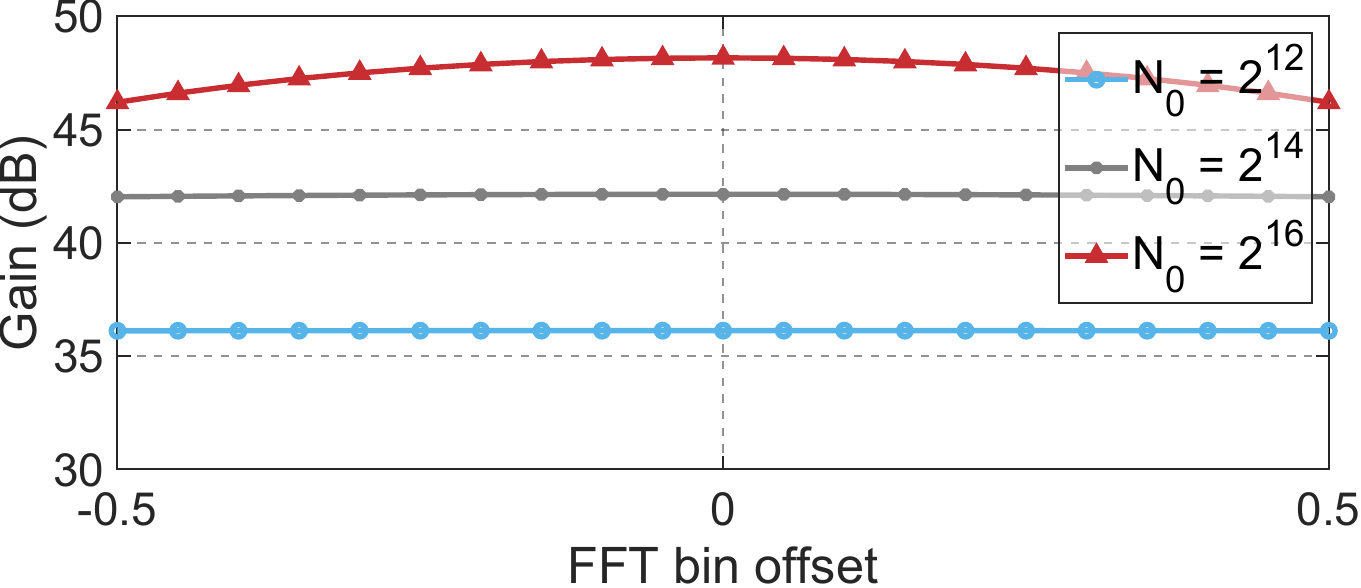}
    \vspace{-2mm}
    \caption{FFT process gain with different segment lengths and sub-bin offsets.}
    \vspace{-3mm}
    \label{fig:process_gain}
\end{figure}

Second, we examine the impact of sub-bin frequency offsets on process gain.  
In practice, the analog-modulated sensing signal may not align exactly with FFT bin $k_0$.  
To estimate the worst-case process gain, we assume the true backscatter frequency can fall anywhere within the interval $\left[k_0-0.5,\,k_0+0.5\right]$ and re-calculate Eq.~\ref{eq:dft} under this condition.  

For illustration, we vary $N_0$ from $2^{12}$ to $2^{16}$ while fixing the FFT size at $N_{\text{FFT}} = 2^{16}$.  
The results in Fig.~\ref{fig:process_gain} plot the process gain (y-axis) versus sub-bin offset (x-axis). Two key observations emerge:  
(1) Longer segment lengths $N_0$ yield linearly larger process gain, consistent with Eq.~\ref{eq:process_gain}.  
(2) Even with the maximum offset of $\pm0.5$ bin, the process gain only drops by \SI{1.96}{\decibel} at $N_0=2^{16}$. For smaller $N_0$, this variation becomes negligible.

\begin{figure}
    \centering
    \includegraphics[width=0.80\linewidth]{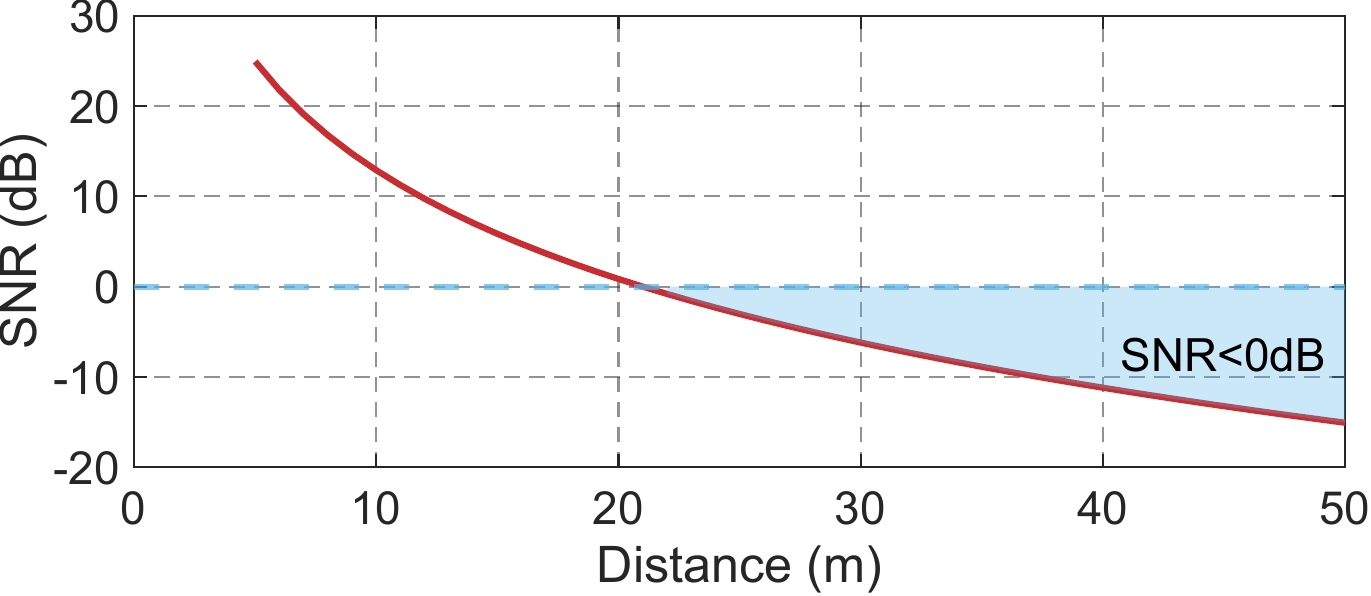}
    \vspace{-3mm}
    \caption{SNR changes with distance.}
    \vspace{-4mm}
    \label{fig:raw_snr}
\end{figure}

Finally, we determine the segment length $N_0$ based on the desired communication range.  
Our goal is to achieve tens of meters under the midpoint deployment condition, where Tx–tag and tag–Rx distances ($d_1$ and $d_2$) are equal.  
This setting represents the most critical case.  
The raw SNR under this condition is given by:
\begin{align}
    \text{SNR} =\ 
    &\underbrace{P_t + G_t + 2G_{\text{tag}} - 2L_{\text{path}}(d) + G_r}_{\text{Signal Power (dBm)}} \nonumber \\
    &\quad - \underbrace{\big(-174\,\text{dBm/Hz} + 10\log_{10}\text{BW} + \text{NF}\big)}_{\text{Noise Power (dBm)}}, \label{eq:snr}
\end{align}
where $G_t$, $G_{\text{tag}}$, and $G_r$ are the antenna gains of the Tx, tag, and Rx;  
$L_{\text{path}}(d)$ is the path loss for distance $d$ (with $d_1=d_2=d$);  
$BW$ is the Rx bandwidth; and $NF$ is the Rx noise figure.  

Figure~\ref{fig:raw_snr} plots the resulting SNR versus distance for a \SI{2.4}{\giga\hertz} carrier, $P_t=\SI{26}{dBm}$, antenna gains of \SI{0}{dBi}, and $NF=\SI{4}{\decibel}$.  
The SNR falls below \SI{0}{\decibel} at \SI{21}{\meter}, where conventional modulation schemes fail, and further drops to \SI{-15.1}{\decibel} at \SI{50}{\meter}.  

To maintain reliable communication at such low SNRs, $N_0$ must be chosen to provide sufficient process gain for accurate peak detection of both data and pilot signals.  
Unlike digital communication systems, which are evaluated by bit error rate (BER), \sys employs analog modulation; hence we adopt \textit{peak detection rate} as the success metric.  

Let $f_{\text{tag}}$ with fractional bin offset fall within FFT bin $k_0$.  
If $X[k]$ denotes the FFT output, then $X[k]\sim \mathcal{N}(0,N_0\sigma^2)$ for $k\neq k_0$, and $X[k_0]\sim \mathcal{N}(AN_0,N_0\sigma^2)$.  
Thus, the probability of correct peak detection is:
\begin{equation}
    P_{\text{detect}} = \Pr\left( |X[k_0]| > \max_{k \ne k_0} |X[k]| \right),
\end{equation}
where $|X[k]|$ follows a Rayleigh distribution and $|X[k_0]|$ a Rice distribution.  

\begin{figure} 
\centering 
\includegraphics[width=0.8\linewidth]{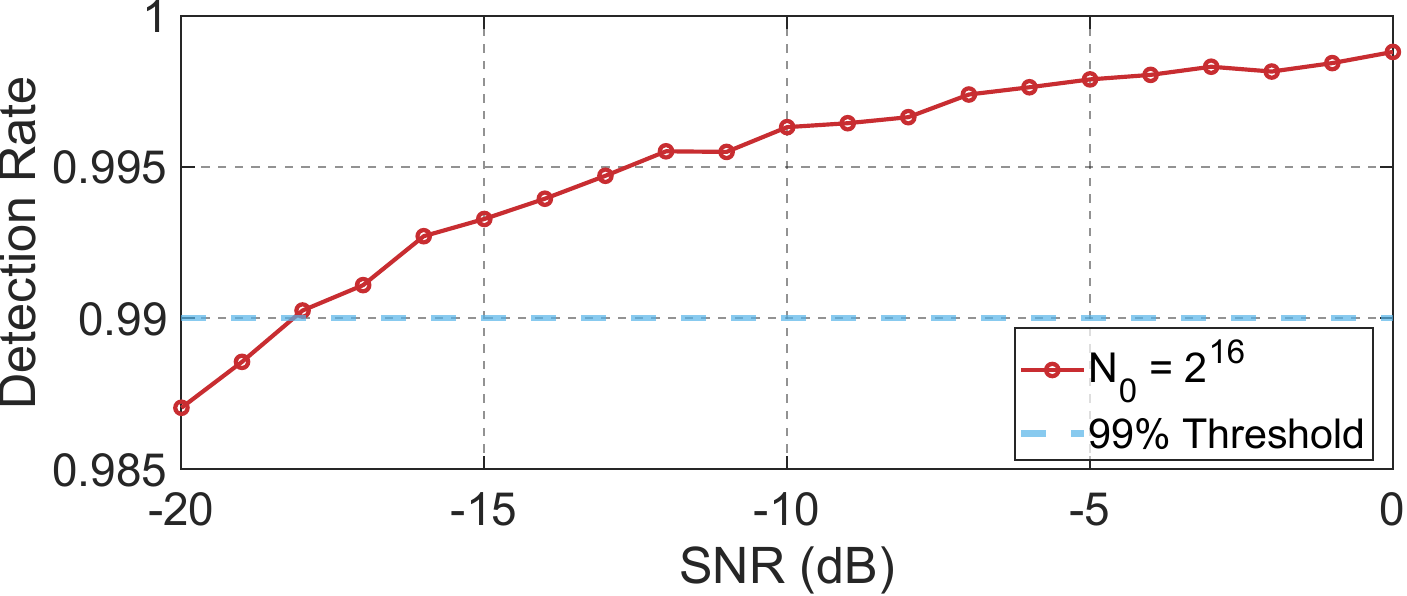} 
\vspace{-3mm} 
\caption{Peak detection rates under different SNR.} 
\vspace{-4mm} 
\label{fig:snr_detection} 
\end{figure}

We evaluate $N_0=2^{16}$ under varying SNR using Monte Carlo simulation.  
As shown in Fig.~\ref{fig:snr_detection}, the detection rate exceeds 99\% at \SI{-18}{\decibel} SNR, theoretically supporting operation at \SI{50}{\meter} under midpoint deployment.  
In practice, path loss at \SI{2.4}{\giga\hertz} exceeds the ideal free-space model, reducing the achievable range. Experimental end-to-end sensing results are presented in Sec.~\ref{subsec:los}.

\vspace{-2mm}
\subsection{FDMA Concurrent Transmissions}\label{subsec:fdma}
FDMA transmissions are achieved by assigning a unique bias resistance, $R_{\text{bias}}$, to each \sys tag. A critical challenge in this approach is determining the appropriate $R_{\text{bias},i}$ value for each tag $i$.

\begin{figure}
    \centering
    \includegraphics[width=0.80\linewidth]{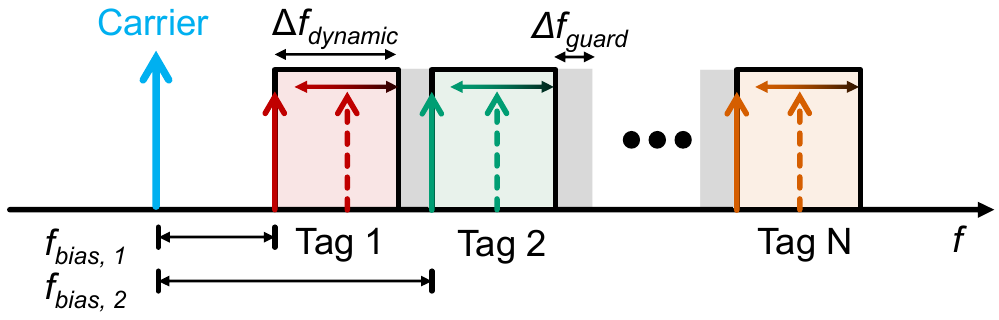}
    \vspace{-3mm}
    \caption{Spectrum planning for FDMA transmissions.}
    \vspace{-4mm}
    \label{fig:spectrum_plan}
\end{figure}

\subsubsection{Overall Spectrum Planning}
To maximize spectral efficiency, we pack each tag's frequency band contiguously to eliminate unnecessary gaps, as illustrated in Fig.~\ref{fig:spectrum_plan}. By adjusting $R_{\text{bias}}$, the incident carrier is tuned to a tag's designated starting frequency. The total frequency span allocated to each tag comprises two components:
\begin{enumerate}[leftmargin=*]
    \item The \textbf{dynamic range}, $\Delta f_{\text{dynamic}}$, to accommodate frequency variations induced by the temperature-dependent sensing data.
    \item A \textbf{guard band}, $\Delta f_G$, required to tolerate frequency drift inherent in the bias resistor itself.
\end{enumerate}

We first derive the dynamic range ($\Delta f_{\text{dynamic}}$) resulting from the sensing process, and then determine the necessary guard band ($\Delta f_G$) in the subsequent subsection.

\subsubsection{Frequency Dynamic Range}
Equations~\ref{eq:finalf1} and~\ref{eq:finalf2} establish a linear relationship between the backscatter frequency and the temperature $T$. The resulting frequency dynamic range, $\Delta f_{\text{dynamic}}$, is therefore:
\begin{equation}
    \Delta f_{\text{dynamic}} = kI_0 \big(R_{\text{sense}}(T_{\max}) - R_{\text{ref}}\big),
\end{equation}
where $T_{\max}$ is the upper bound of the target temperature range $[T_{\min},T_{\max}]$, and we assume $R_{\text{ref}} < R_{\text{sense}}(T_{\min})$. Since the PT1000 sensor's resistance increases monotonically with temperature, we use Eq.~\ref{eq:rsense} to compute $R_{\text{sense}}(T_{\max}) = \SI{1758.6}{\ohm}$. In our implementation, we set $R_{\text{ref}}=\SI{300}{\ohm}$, corresponding to a virtual temperature of \SI{-173}{\celsius}, which lies safely outside the sensing range. Given the system parameter $kI_0 = \SI{56.4}{\per\second\per\ohm}$, the required dynamic range is calculated as $\Delta f_{\text{dynamic}} = \SI{82.3}{\kilo\hertz}$.

\begin{figure}
    \centering
    \includegraphics[width=0.80\linewidth]{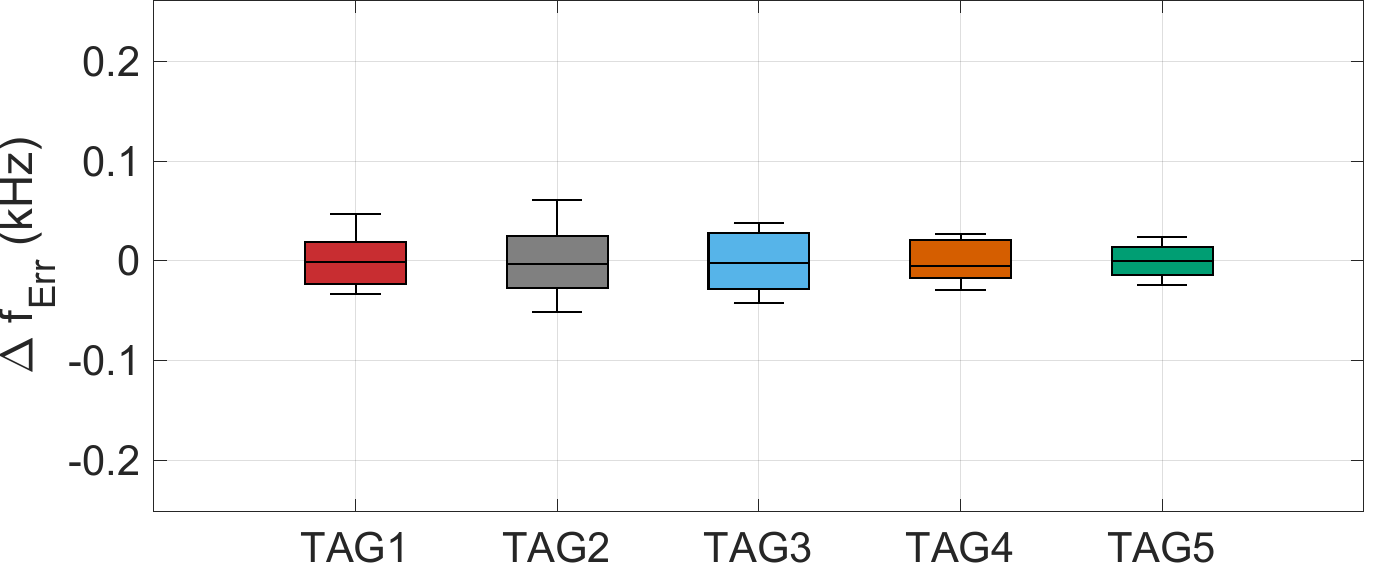}
     \vspace{-3mm}
    \caption{Measured variations of pilot frequencies across tags with different frequencies.}
    \vspace{-4mm}
    \label{fig:freq_vary}
\end{figure}

\subsubsection{Guard Interval Design}
Guard intervals are essential to mitigate inter-channel interference (ICI) in FDMA transmissions. ICI arises due to frequency drift in each tag’s pilot and data peaks, caused by random voltage-controlled oscillator (VCO) frequency errors $\Delta f_{\mathrm{Err}}$ that occur during startup. As illustrated in Fig.~\ref{fig:spectrum_plan}, this drift introduces uncertainty in the boundaries of each tag’s frequency search window. Although the frequency error for an individual tag can be calibrated using Eq.~\ref{eq:f2r}, a common frequency offset across multiple tags may shift all spectra simultaneously, resulting in overlap between adjacent search windows.

To determine the necessary guard interval, we empirically characterize the VCO frequency variations. Five \sys prototypes are configured with distinct pilot frequencies, while an analog signal generator supplies the incident carrier. The receiver remains active continuously for \SI{10}{\second} to avoid frequency fluctuations caused by restarting. The pilot frequencies for Tag\#1–5 are set to \SI{310}{\kilo\hertz}, \SI{406}{\kilo\hertz}, \SI{508}{\kilo\hertz}, \SI{603}{\kilo\hertz}, and \SI{701}{\kilo\hertz}, respectively. The measured variations in $\Delta f_{\mathrm{Err}}$, shown in Fig.~\ref{fig:freq_vary}, exhibit a range of approximately \SI{0.1}{\kilo\hertz}. A similar level of variation is observed in the data peaks when $R_{\text{sense}}$ is fixed at $R_{\text{sense}}(T_{\max}) = \SI{1758.6}{\ohm}$ using a resistor.

Based on these measurements, we set the guard interval to \SI{0.12}{\kilo\hertz}, giving each tag an effective bandwidth of $BW_{\text{tag}}=\Delta f_{\text{dynamic}}+\Delta f_{\text{guard}}\approx\SI{82.4}{\kilo\hertz}$ and the $i^{\text{th}}$ tag a bias resistance of $R_{\text{bias},i}=i\,BW_{\text{tag}}/(I_0k)$.
With a receiver bandwidth of \SI{2}{\mega\hertz}, the system can support up to 12 concurrent tags using double-sideband modulation, or 24 tags with single-sideband modulation. Achieving full spectrum utilization also requires single-sideband and harmonic-free modulation in the backscatter circuit—techniques addressed in prior work \cite{hitchhike,ofdmaBS,inductorfree,loraBS} and thus beyond the scope of this paper.

\vspace{-2mm}
\section{Implementation}\label{sec:implementation}

\begin{figure}[t]
\centering
\includegraphics[width=0.7\linewidth]{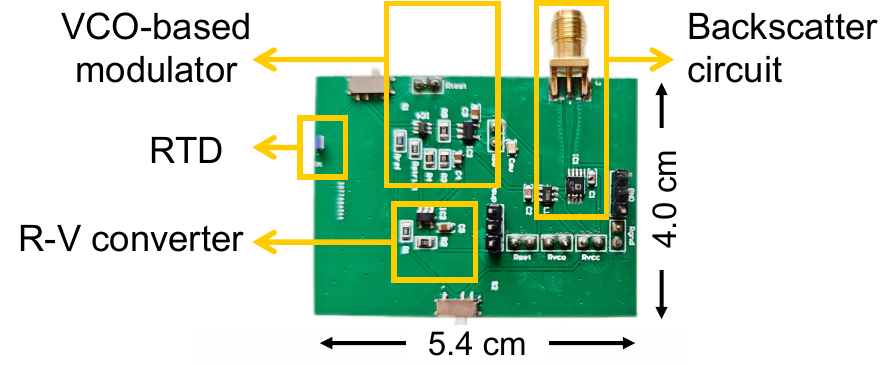}
\vspace{-3mm}
\caption{Hardware prototype of the \sys tag.}
\vspace{-4mm}
\label{fig:tag_proto}
\end{figure}

We prototype the \sys tag on a printed circuit board (PCB) with an FR4 substrate, measuring \SI{5.4}{\centi\meter} $\times$ \SI{4.0}{\centi\meter}, as shown in Fig.~\ref{fig:tag_proto}. The primary functional blocks include a VCO-based modulator, a resistance temperature detector (RTD), a resistance-to-voltage (R–V) converter, and a backscatter circuit. The VCO is implemented using a commercial LTC6990 oscillator~\cite{LTC6990}, the RTD is a Class-B PT1000 sensor, and the R–V converter consists of a passive current source—a large resistor connected to the supply—which generates a nearly constant bias current of $I_0 \approx \SI{7}{\micro\ampere}$. The backscatter function is realized using an ADG902 RF switch. Key prototype parameters are set as follows: $kI_0 = \SI{56.4}{\per\second\per\ohm}$ and $R_{\text{ref}} = \SI{300}{\ohm}$.

\textbf{Power consumption.} Using a Keysight 34465A multimeter, we measure \SI{239}{\micro\watt} for the entire tag with all circuits active at a 100\% duty cycle. This is \SI{60.2}{\percent} below the \SI{600}{\micro\watt} peak power we measure for the HDC1080 alone during temperature conversion (Fig.~\ref{fig:mems_bg}b).

\textbf{IC simulation.} Further power savings can be achieved through a custom integrated circuit (IC) implementation. We simulate the \sys tag in an SMIC \SI{40}{\nano\meter} process, following the architecture depicted in Fig.~\ref{fig:tag_mod}. The design employs a leakage-based VCO~\cite{tcasi,sscl} and reduces the bias current to $I_0 = \SI{1}{\nano\ampere}$. Across the operating frequency range of our prototype, the simulated IC power consumption ranges from \SI{11}{\nano\watt} to \SI{438}{\nano\watt}, depending on the configured VCO frequency. This represents a reduction in power consumption by a factor of $1300\times$ compared to the MEMS sensor chip.

\vspace{-3mm}
\section{Evaluation}
\subsection{Experimental Setup}
We employ two USRP B210 software-defined radios (SDRs) as the transmitter (Tx) and receiver (Rx), both operating at \SI{2.4}{\giga\hertz}. The output of the USRP Tx is amplified to \SI{26}{dBm} using a commercial power amplifier (PA)~\cite{SKY65135} unless otherwise specified, and the Rx bandwidth is configured to \SI{2}{\mega\hertz}. All devices use a \SI{2.4}{\giga\hertz} antenna with \SI{2}{dBi} gain.

To emulate arbitrary and controllable temperature states of the PT1000 RTD, we utilize a mechanically programmable resistor with an abacus-like design. This resistor can be tuned from \SI{0.1}{\ohm} to \SI{1}{\mega\ohm} in \SI{0.1}{\ohm} increments, effectively mimicking the behavior of a PT1000 sensor across a wide range of temperatures. In the default configuration, we evaluate two tags: one equipped with an actual PT1000 sensor for real-time environmental temperature sensing, and another using the programmable resistor to emulate the PT1000 under various predefined temperature states.

\vspace{-2mm}
\subsection{Sensing Accuracy}
We first evaluate the sensing accuracy of \sys under high signal-to-noise ratio (SNR) conditions to validate the temperature sensing performance of our design. A randomly selected tag is placed equidistant (\SI{1}{\meter}) between the transmitter (Tx) and receiver (Rx). The Tx output power is set to \SI{-10}{dBm}. The sensing resistance $R_{\text{sense}}$ is varied using a programmable resistor to emulate different temperatures. We sweep the temperature from \SI{-100}{\celsius} to \SI{200}{\celsius} in increments of \SI{10}{\celsius}.

\begin{figure}[t]
    \centering
    \begin{subfigure}{0.46\linewidth}
        \centering
        \includegraphics[width=0.99\linewidth]{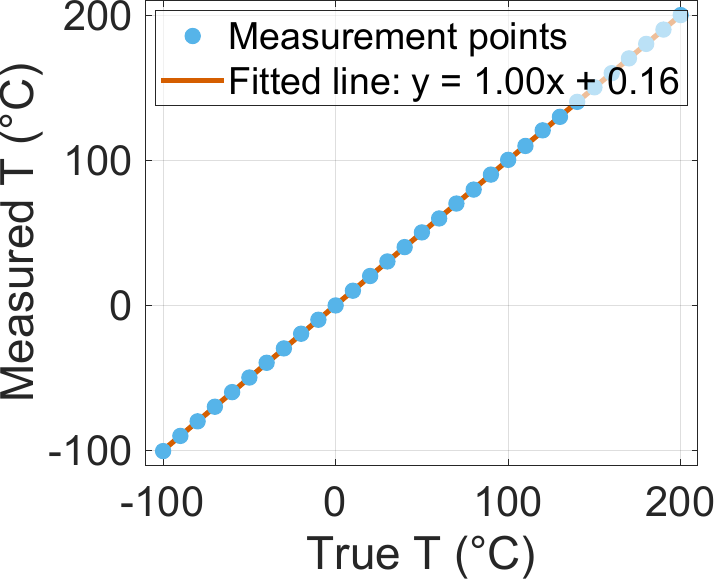}
        \vspace{-5mm}
        \caption{}
        \vspace{-3mm}
        \label{fig:error_accu}
    \end{subfigure}
    \hfill
    \begin{subfigure}{0.46\linewidth}
        \centering
        \includegraphics[width=0.99\linewidth]{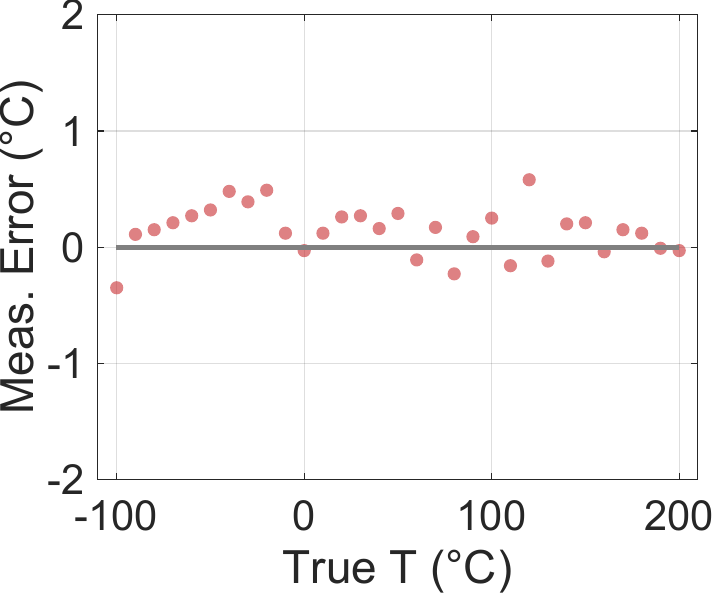}
        \vspace{-5mm}
        \caption{}
        \vspace{-3mm}
        \label{fig:error_val}
    \end{subfigure}
    \caption{Temperature sweep. (a) Emulated and measured temperatures. (b) Signed errors (MAE of \SI{0.25}{\celsius}).}
    \vspace{-5mm}
    \label{fig:temp_accu}
\end{figure}

Figure~\ref{fig:temp_accu}a compares the measured and emulated temperatures. A linear fit gives $y = 1.00x + 0.16$. Across the full sweep, the mean absolute error (MAE) is \SI{0.25}{\celsius}, and the signed errors range from \SI{-0.35}{\celsius} to \SI{0.58}{\celsius} (Fig.~\ref{fig:temp_accu}b). For reference, the HDC1080 datasheet specifies a temperature accuracy of $\pm$\SI{0.20}{\celsius}~\cite{TI_HDC1080}.

\vspace{-3mm}
\subsection{Indoor Performance}
We evaluate the line-of-sight (LoS) and non-line-of-sight (NLoS) performance of \sys using two tags. One tag (TAG1) uses a PT1000 RTD to monitor ambient temperature, while the other (TAG2) uses a programmable resistor to emulate a fixed sensing resistance corresponding to \SI{200}{\celsius}. For ground-truth temperature measurement with the RTD, we directly measure its resistance using a digital multimeter and convert it to temperature using the inverse Callendar–Van Dusen (CVD) relation, $g^{-1}(R)$.

\subsubsection{LoS Experiments} \label{subsec:los}
\begin{figure}[t]
\centering
\begin{subfigure}{0.46\linewidth}
\centering
\includegraphics[width=0.99\linewidth]{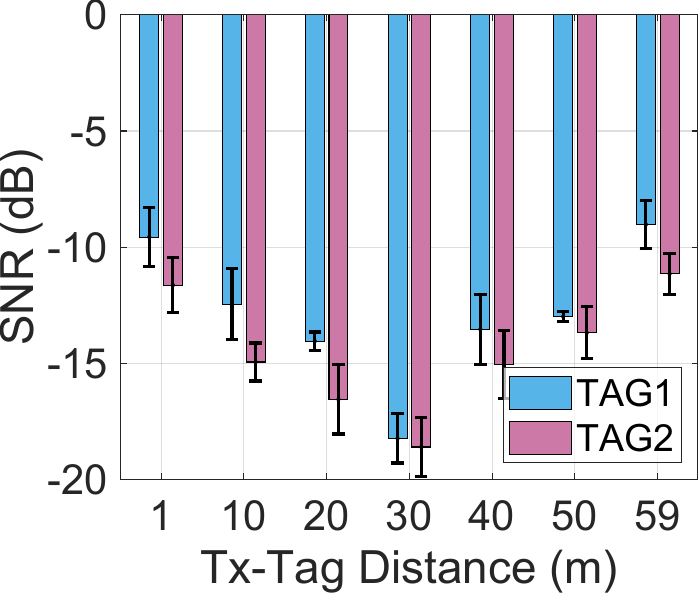}
\vspace{-5mm}
\caption{}
\vspace{-3mm}
\label{fig:los_snr}
\end{subfigure}
\hfill
\begin{subfigure}{0.46\linewidth}
\centering
\includegraphics[width=0.99\linewidth]{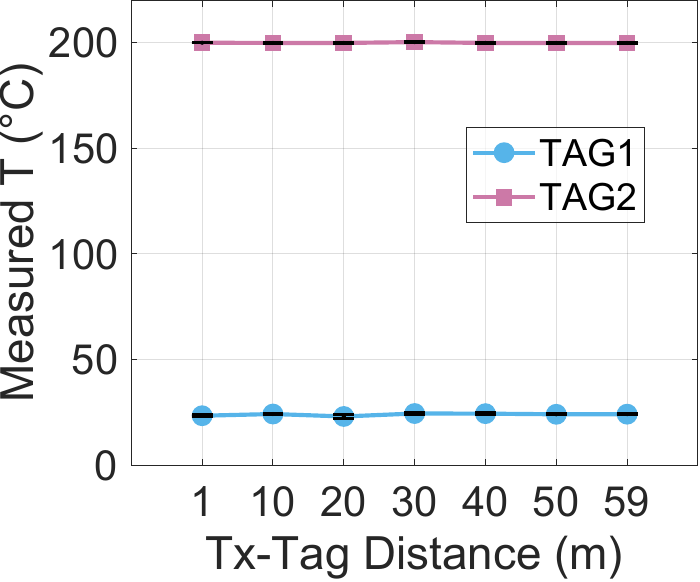}
\vspace{-5mm}
\caption{}
\vspace{-3mm}
\label{fig:los_temp}
\end{subfigure}
\caption{LoS performance at different Tx–tag distances. (a) SNR. (b) Measured temperature.}
\vspace{-5mm}
\label{fig:los_exp}
\end{figure}

We conduct the LoS experiment in an office building corridor. We place the tag on the direct path between the Tx and Rx, which are separated by \SI{60}{\meter}. The Tx power is amplified to \SI{26}{dBm} using the PA. The temperature sensing error (deviation of measured $T$ from the ideal value) and the SNR at various Tx–tag distances are shown in Fig.~\ref{fig:los_exp}.

As seen in Fig.~\ref{fig:los_snr}, the SNR values remain below \SI{0}{\decibel} at all distances due to the high path loss at \SI{2.4}{\giga\hertz}. The lowest SNR occurs when the tag is positioned at the midpoint, \SI{30}{\meter} from the Tx, where the SNR drops to \SI{-18.2}{\decibel} for TAG1 and \SI{-18.6}{\decibel} for TAG2. Despite these low SNR conditions, \sys maintains high sensing accuracy. As shown in Fig.~\ref{fig:los_temp}, both tags achieve temperature errors below \SI{0.5}{\celsius}.

The SNR initially decreases from \SI{1}{\meter} to \SI{30}{\meter} and then increases from \SI{30}{\meter} to \SI{59}{\meter}. This behavior occurs because backscatter communication experiences double path loss (Tx–tag and tag–Rx), making the midpoint the most challenging scenario.

\begin{figure}
\centering
\includegraphics[width=0.80\linewidth]{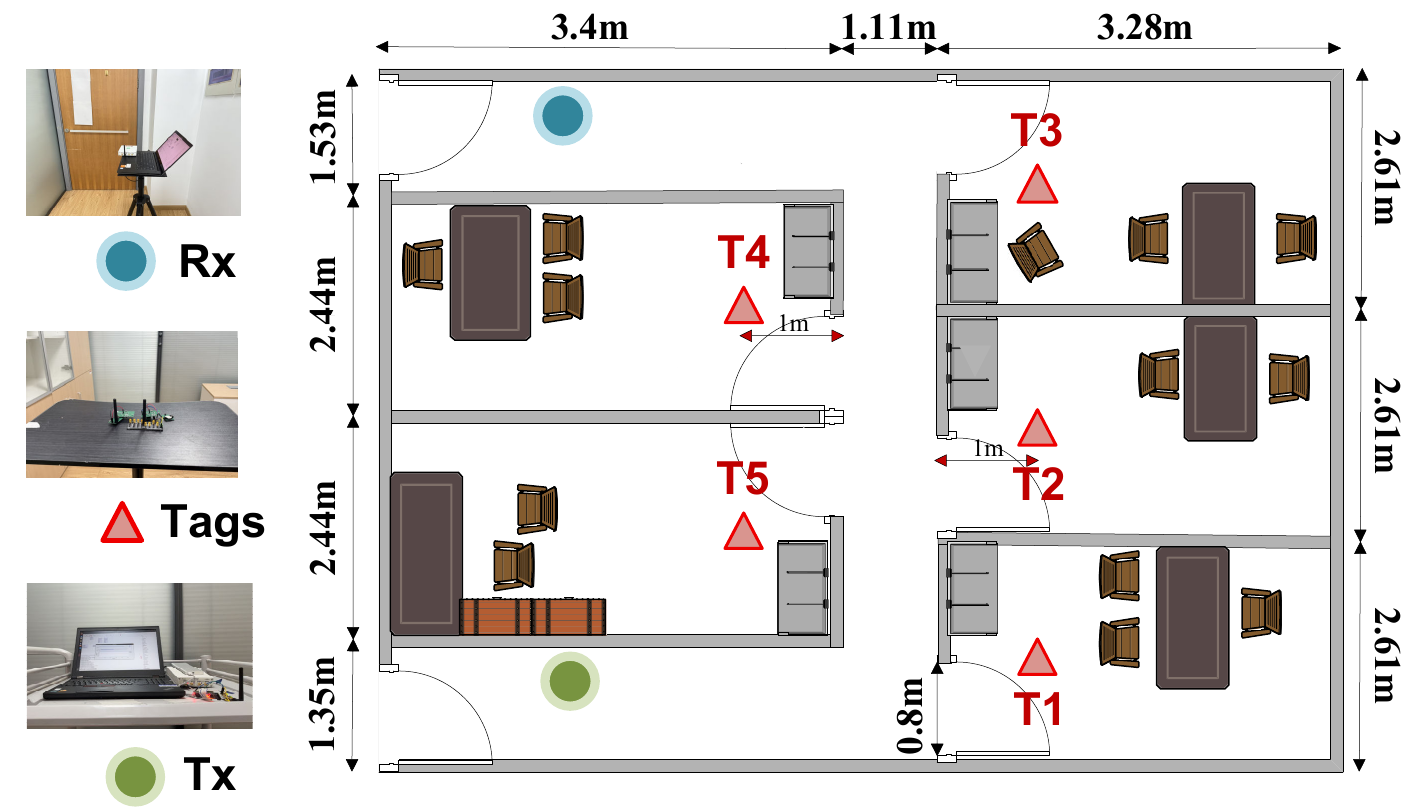}
\vspace{-3mm}
\caption{NLoS experimental setup.}
\vspace{-5mm}
\label{fig:nlos}
\end{figure}

\vspace{-0mm}
\subsubsection{NLoS Experiments}
We conducted non-line-of-sight (NLoS) experiments in an office environment containing several interior walls that partition the space into multiple rooms. This setup demonstrates the ability of \sys to provide reliable coverage throughout an entire room, even in challenging conditions with metallic obstacles. The office measures \SI{7.8}{\meter} by \SI{7.8}{\meter}, with walls made of glass and aluminum alloy.

\begin{figure}[t]
\centering
\begin{subfigure}{0.46\linewidth}
\centering
\includegraphics[width=0.99\linewidth]{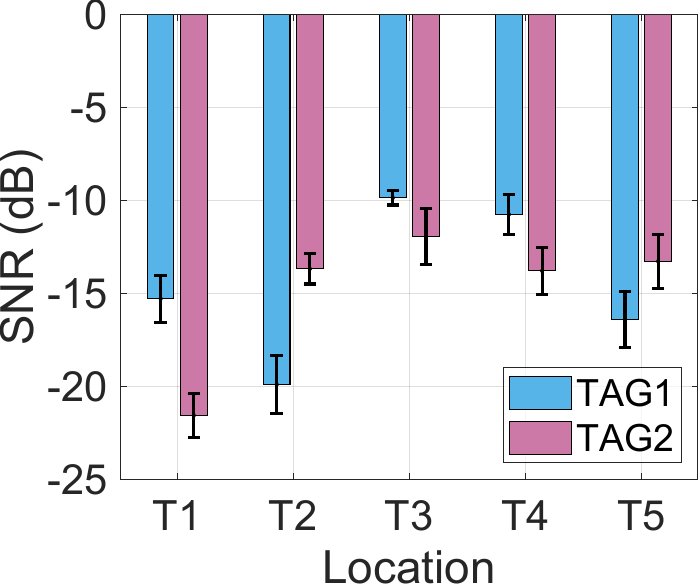}
\vspace{-5mm}
\caption{}
\vspace{-3mm}
\label{fig:nlos_snr}
\end{subfigure}
\hfill
\begin{subfigure}{0.46\linewidth}
\centering
\includegraphics[width=1\linewidth]{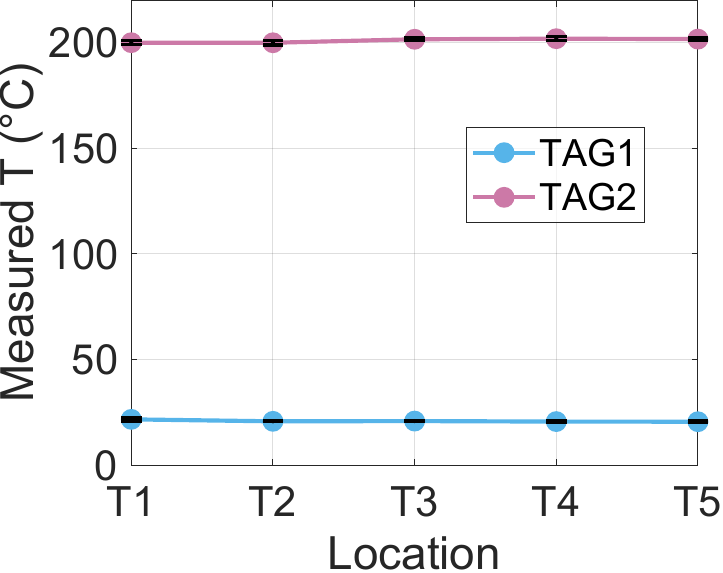}
\vspace{-5mm}
\caption{}
\vspace{-3mm}
\label{fig:nlos_temp}
\end{subfigure}
\caption{NLoS performance at different indoor locations. (a) SNR. (b) Measured temperature.}
\vspace{-4mm}
\label{fig:nlos_exp}
\end{figure}

The floor plan and a detailed illustration of the experimental setup are provided in Fig.~\ref{fig:nlos}. The transmitter (Tx) is positioned at the lower entrance of the office, while the receiver (Rx) is placed at the upper entrance. We evaluate the two tags at five distinct locations (T1--T5), distributed across different sub-rooms. For each location, both tags are measured sequentially. In this configuration, the Tx–tag and tag–Rx communication paths traverse multiple walls. The resulting SNR values and measured temperatures for all tag and location combinations are shown in Fig.~\ref{fig:nlos_exp}.

As shown in Fig.~\ref{fig:nlos_snr}, the SNR is particularly low at certain locations. For example, at location $T1$ with TAG2, the SNR drops to \SI{-21.6}{\decibel}, presenting a significant challenge for reliable sensing. Nevertheless, as illustrated in Fig.~\ref{fig:nlos_temp}, TAG2 maintains a sensing error of $\pm$\SI{1.0}{\celsius} even under these harsh conditions. These results underscore the robustness and reliability of the \sys design. Furthermore, they indicate that \sys is well-suited for a variety of practical applications—such as smart homes, smart hospitals, and elderly care facilities—where accurate and reliable temperature sensing is essential for intelligent environmental control and enhanced quality of life.

\vspace{-2mm}
\subsection{Outdoor Performance}
\begin{figure}[t]
\centering
\includegraphics[width=0.80\linewidth]{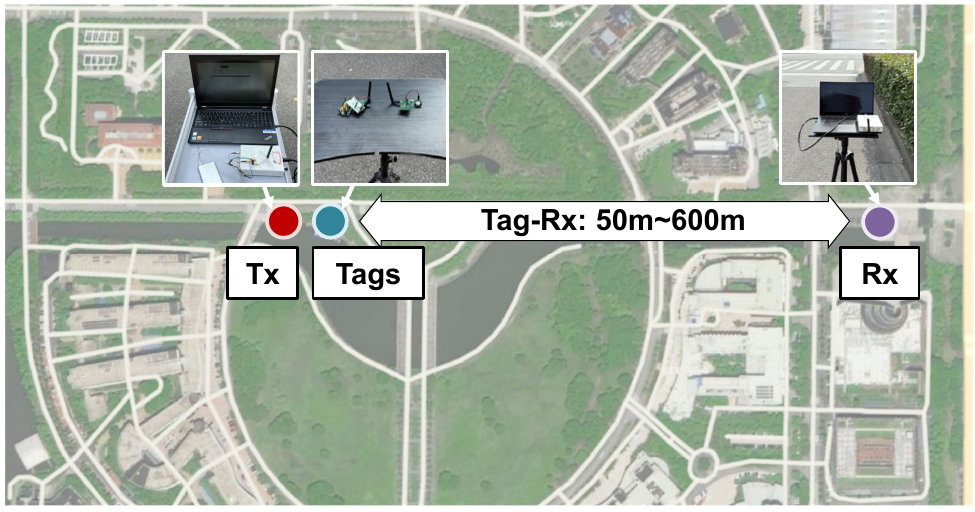}
\vspace{-2mm}
\caption{Outdoor experimental setup.}
\vspace{-3mm}
\label{fig:outdoor}
\end{figure}

\begin{figure}[t]
\centering
\begin{subfigure}{0.46\linewidth}
\centering
\includegraphics[width=0.99\linewidth]{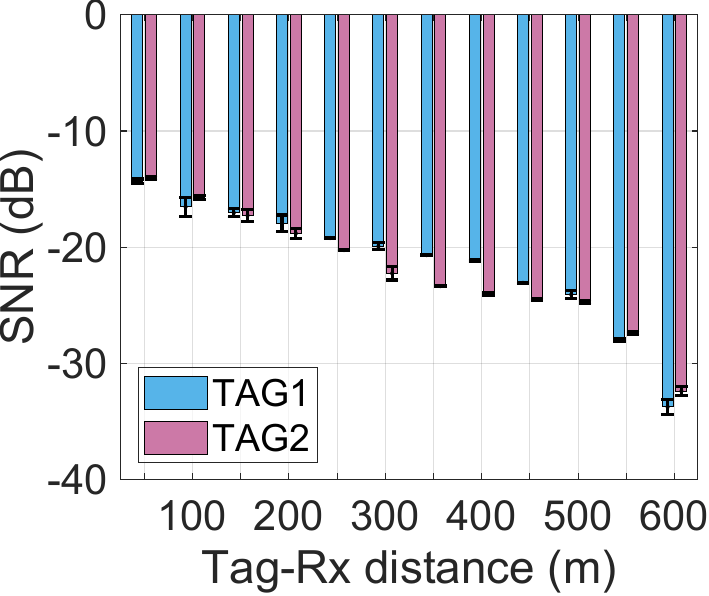}
\vspace{-5mm}
\caption{}
\vspace{-3mm}
\label{fig:outdoor_snr}
\end{subfigure}
\hfill
\begin{subfigure}{0.46\linewidth}
\centering
\includegraphics[width=0.99\linewidth]{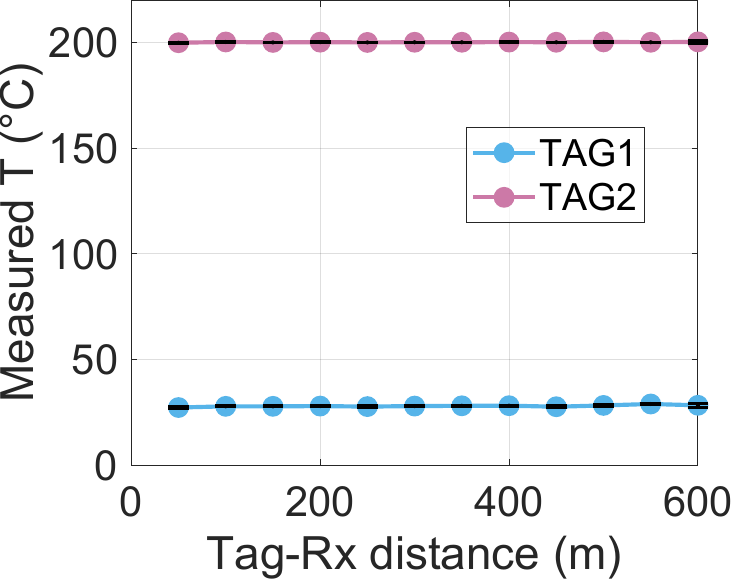}
\vspace{-5mm}
\caption{}
\vspace{-3mm}
\label{fig:outdoor_temp}
\end{subfigure}
\caption{Outdoor performance at different tag–Rx distances. (a) SNR. (b) Measured temperature.}
\vspace{-5mm}
\label{fig:outdoor_exp}
\end{figure}

All range tests use a bistatic Tx--tag--Rx geometry. The indoor midpoint case is \SI{30}{\meter}+\SI{30}{\meter}, including both path losses; outdoors (Fig.~\ref{fig:outdoor}), a helper Tx remains \SI{1}{\meter} from the tag while the Rx moves from \SIrange{50}{600}{\meter}, matching the Ambient-IoT assisting-node topology \cite{missingLink}. SNR reaches \SI{-28}{\decibel} at \SI{550}{\meter} and \SI{-33}{\decibel} at \SI{600}{\meter}, yet temperature error remains below $\pm$\SI{1}{\celsius} (Fig.~\ref{fig:outdoor_exp}). This supports wide-area monitoring such as smart farming.

\vspace{-3mm}
\subsection{Concurrent Transmission}
\begin{figure}[t]
\centering
\includegraphics[width=0.90\linewidth]{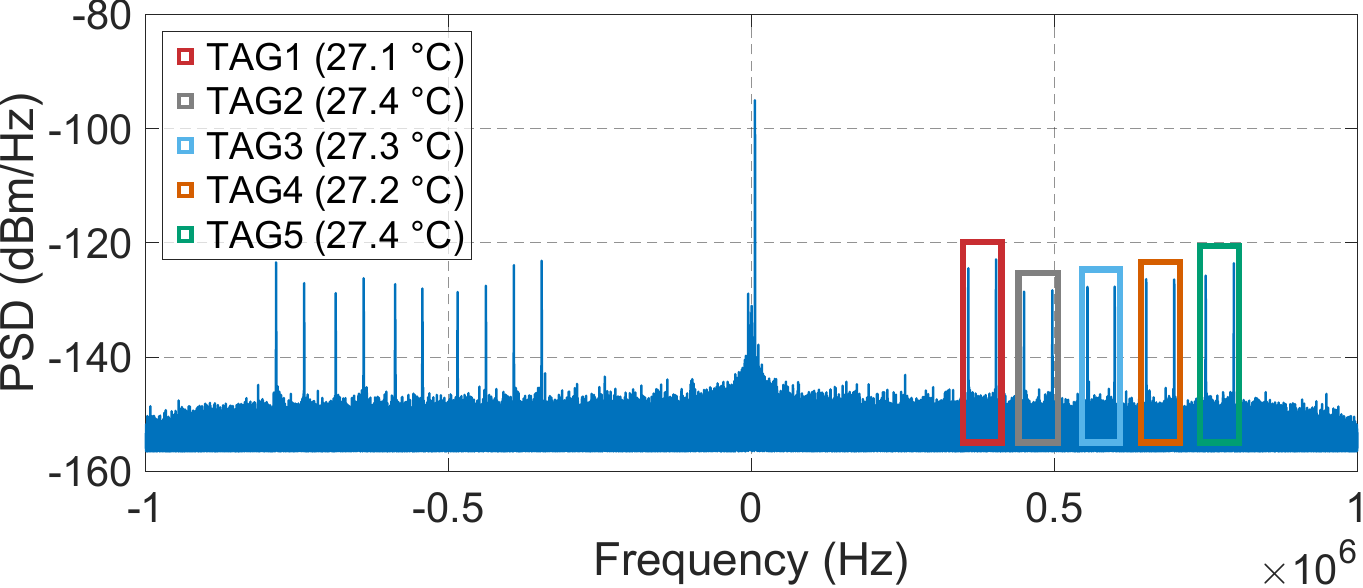}
\vspace{-4mm}
\caption{Five-tag FDMA spectrum and temperature results.}
\vspace{-4mm}
\label{fig:fdma}
\end{figure}

We operate five PT1000 tags simultaneously over a \SI{2}{\meter} Tx--Rx link at \SI{-10}{dBm}. Figure~\ref{fig:fdma} separates their FDMA signals; measured temperatures span \SIrange{27.1}{27.4}{\celsius} around a \SI{27.2}{\celsius} standalone-PT1000 reference, with every tag within $\pm$\SI{0.2}{\celsius}. This consistency shows that concurrent transmission preserves single-tag sensing accuracy.

\begin{figure}[t]
    \centering
    \captionsetup{skip=5pt,justification=raggedright}
    \includegraphics[width=\linewidth]{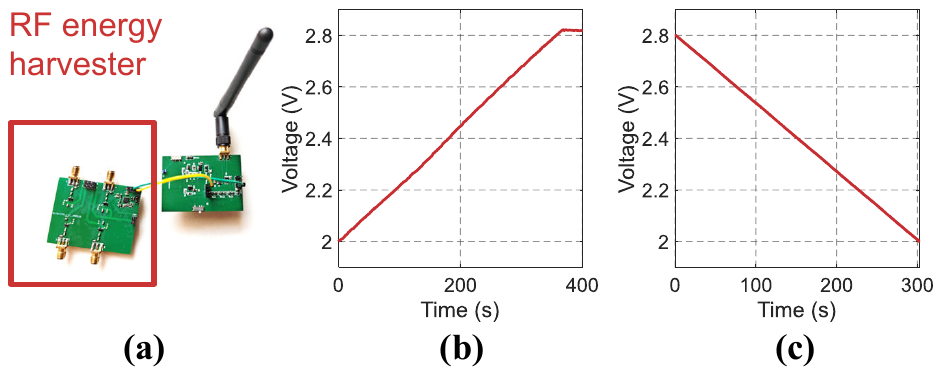}
    \caption{Battery-free operation: (a)~hardware, (b)~charging, and (c)~discharging.}
    \label{fig:rfeh}
\end{figure}

\vspace{-1mm}
\subsection{Battery-free Operation}
Battery-free operation integrates a single-stage SMS7630 Dickson rectifier, BQ25570 power manager, and \SI{90}{\milli\farad} capacitor (Fig.~\ref{fig:rfeh}). A \SI{0}{dBm} input emulates RF power about \SI{1}{\meter} from a Wi-Fi access point. The capacitor charges from \SI{2}{\volt} to \SI{2.8}{\volt} in \SI{368}{\second} and powers the tag for \SI{302}{\second} during discharge. The tag is active for \SI{45.1}{\percent} of the full \SI{670}{\second} charge--discharge cycle. Sustained operation requires \SI{-19}{dBm}; an ASIC would further reduce this threshold (Sec.~\ref{sec:implementation}).

\begin{figure}[t]
    \centering
    \captionsetup{skip=5pt,justification=raggedright}
    \captionsetup[subfigure]{skip=3pt}
    \begin{subfigure}[b]{0.50\linewidth}
        \centering
        \includegraphics[width=\linewidth]{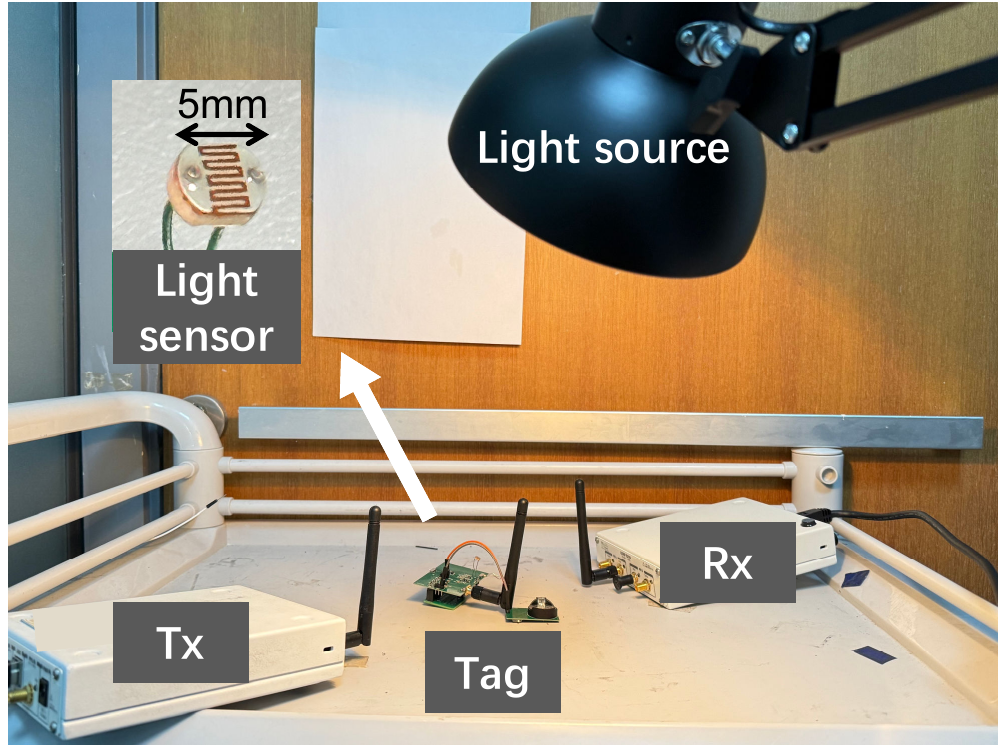}
        \caption{}
        \label{fig:lux_setup}
    \end{subfigure}
    \hfill
    \begin{subfigure}[b]{0.46\linewidth}
        \centering
        \includegraphics[width=\linewidth]{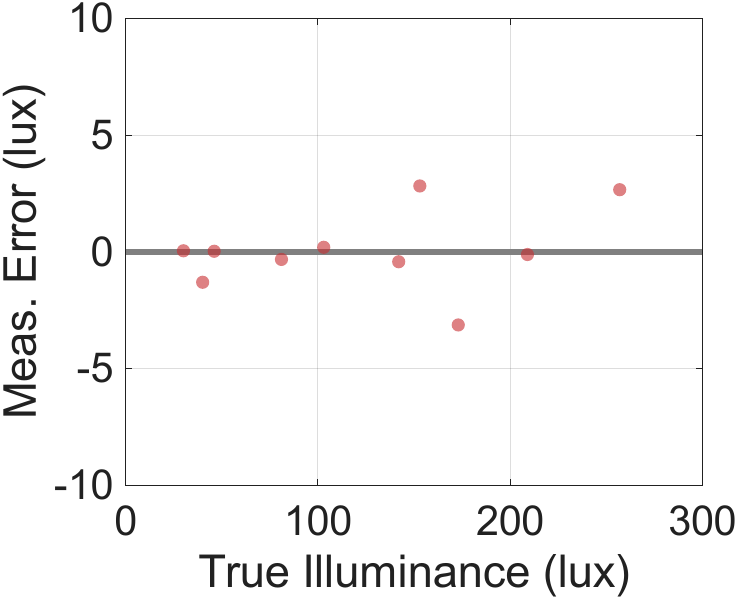}
        \caption{}
        \label{fig:lux_error}
    \end{subfigure}
    \caption{Light-sensing extension: (a)~setup and (b)~measurement errors.}
    \label{fig:light_accu}
\end{figure}

\subsection{Extension to Light Sensing}
\label{subsec:extension_lux}
We replace the RTD with a GL5528 photoresistor to demonstrate that \sys extends beyond temperature sensing (Fig.~\ref{fig:light_accu}). The tag is placed midway between the Tx and Rx, \SI{50}{\centi\meter} from each, with transmit power set to \SI{-10}{dBm}. A dimmable lamp varies illuminance from \SIrange{30}{257}{lux}. Measurement error remains below \SI{4.2}{\percent} under \SI{40}{lux} and below \SI{1.8}{\percent} above it. For context, the OPT3001 datasheet lists linearity values of \SI{5}{\percent} below \SI{40}{lux} and \SI{2}{\percent} above \SI{40}{lux} under its specified test conditions \cite{TI_OPT3001}. This result confirms that the same architecture supports another passive resistive transducer without sensor-side digitization.

\section{Discussion}\label{sec:discussions}

\noindent\textbf{Choice of temperature sensing.}
Temperature is representative of IoT monitoring and of the compensation required by modalities such as pressure and humidity.

\noindent\textbf{Extension to other sensing tasks.}
The current prototype supports passive resistive transducers, including temperature, light, piezoresistive, and chemiresistive sensors. Parameters $k$, $I_0$, and $R_{\text{ref}}$ map the resistance span to a resolvable, non-overlapping frequency span. Strong nonlinearity can amplify low-signal error; capacitive, inductive, and active digital transducers require an additional conversion front end and remain outside the present scope.

\section{Related Work}\label{sec:relatedworks}

\textbf{Analog Backscatter.}
Analog backscatter avoids a conventional on-tag ADC and has enabled audio \cite{mobicom18challenge_rfid_hacking_fun_profit,hybrid_ad_bs}, video \cite{videostreaming}, and environmental or material sensing \cite{wangTagScan,haFoodLiquidSensing2020,RTsense,wangSoilMoistureSensing2020,rfbandaid,Leggiero}. Recent designs improve harmonic resolution \cite{Piumwardane2024UnlockingPotentialLow} or multiplex five sensor channels over one analog chain \cite{Li2026SingleChainAnalog}. Their objectives and power boundaries differ from continuous metrology: Leggiero's \SI{30}{\micro\watt} excludes its sensor module, Matrix's \SI{25.56}{\micro\watt} excludes external sensors, and RF Bandaid reports \SIrange{35}{160}{\micro\watt} prototype power. \sys instead targets calibrated physical-unit recovery from a passive resistive transducer using in-band reference/sensing peak \mbox{separation.}

Commodity-RFID sensing addresses channel sensitivity differently. Impedance-based sensing dynamically scans tag matching states \cite{liSignalbasedImpedancebasedSensing2025}; ZenseTag profiles COTS-sensor RF impedance, tunes resonance, and uses twin-tag differential calibration \cite{ZenseTag}. ZenseTag demonstrates force, soil-moisture, and photodiode sensing over roughly \SIrange{0.5}{1.25}{\meter}. These systems preserve commodity RFID and emphasize impedance codes or classification, whereas \sys redesigns the baseband for continuous measurements, bistatic range, and FDMA sensing.

Task-specific platforms include contact-lens pressure sensing \cite{Cyclops}, persistent temperature/moisture events \cite{Zhao2026DeformInformPersistent}, and soil moisture from RF energy-capture time \cite{Biradavolu2025ECSenseRadio}. \sys instead provides a reusable interface for passive resistive \mbox{transducers.}

\smallskip
\noindent\textbf{MCU-Free Backscatter Design.}
R2B \cite{mobicom20spiscatter} and GoodID \cite{GoodID} reduce MCU/interface transformation but retain an external digital sensor and its conditioning/digitization; GoodID reports \SI{107}{\micro\watt} tag logic versus \SI{295.5}{\micro\watt} for a relay-like design. \sys targets this remaining sensor-side pipeline after MCU removal.

\section{Conclusion}

\sys offloads signal conditioning, calibration, and digitization to the gateway. The complete tag draws \SI{239}{\micro\watt} in continuous operation. With in-band pilot calibration, \sys achieves a mean absolute temperature error of \SI{0.25}{\degreeCelsius} across the emulated PT1000 sweep. We also demonstrate a \SI{600}{\meter} outdoor link, concurrent FDMA transmissions from five tags, and ambient light sensing with a photoresistor.

\pagebreak
\bibliographystyle{plain}
\bibliography{refs_infofix}
		
\end{document}